\documentclass[aip,
]{revtex4-1}

\usepackage{graphicx}
\usepackage{dcolumn}
\usepackage{bm}
\usepackage{url}

\usepackage[utf8]{inputenc}
\usepackage[T1]{fontenc}
\usepackage{mathptmx}
\usepackage{etoolbox}
\usepackage{verbatim}
\usepackage{amsmath}
\usepackage{amssymb}
\usepackage{xcolor}
\usepackage{siunitx}

\makeatletter
\def\@email#1#2{%
 \endgroup
 \patchcmd{\titleblock@produce}
  {\frontmatter@RRAPformat}
  {\frontmatter@RRAPformat{\produce@RRAP{*#1\href{mailto:#2}{#2}}}\frontmatter@RRAPformat}
  {}{}
}%
\makeatother
\begin{document}


\title{Physics-Based Scientific Machine Learning Framework for Attenuation-Aware X-ray Fluorescence Tomography}

\author{Mani Valleti}
\affiliation{NSLS-II, Brookhaven National Laboratory, Upton, NY 11973, USA}
\email[Corresponding author email: ]{svalleti@bnl.gov} 
\author{Lin Yang}
\author{Xiaogang Yang}
\affiliation{NSLS-II, Brookhaven National Laboratory, Upton, NY 11973, USA}

\date{\today}

\newcommand{\cocomment}[1]{%
  \textcolor{purple}{\textbf{[comment:} #1\textbf{]}}%
}

\begin{abstract}
X-ray fluorescence tomography enables three-dimensional elemental mapping, but quantitative modeling is complicated by attenuation of both the incident X-rays and the emitted fluorescence photons. Here, we present a physics-based, differentiable forward model that incorporates incident-beam attenuation and fluorescence self-absorption using GPU-native tensor operations. Incident attenuation is evaluated by cumulative summation, while geometry-dependent fluorescence self-absorption is reformulated as convolution with a detector-specific transport kernel. This formulation enables fast, parallel, and differentiable simulation that can be embedded within iterative reconstruction and broader scientific machine-learning workflows. Synthetic studies show that attenuation-aware modeling substantially improves reconstruction relative to conventional Radon-based approaches and reveal regimes in which limited measurement sensitivity imposes intrinsic recovery limits. We further introduce the Fluorescence Observability Map, a physics-based quantity that estimates the fraction of each voxel's fluorescence contribution expected to remain represented in the acquired data. Because it can be evaluated before fluorescence acquisition when attenuation maps are available, it can help predict poorly observable regions and inform experimental design. Applied to experimental \textit{Arabidopsis} seed tomography, the forward model corrects attenuation-induced intensity underestimation and improves recovery of strongly self-absorbed low-energy fluorescence signals.
\end{abstract}

\maketitle
\section{Introduction}

X-ray fluorescence (XRF) tomography is a non-destructive synchrotron-based imaging technique for quantitative three-dimensional mapping of elemental distributions \cite{DEJONGEReview,DEJONGE400nm}. In XRF tomography, a focused monochromatic X-ray beam is scanned across a sample while the sample is rotated through a series of projection angles; at each position, characteristic fluorescence photons emitted by the constituent elements are recorded with an energy-dispersive detector and assembled into volumetric elemental concentration maps \cite{Schroer_2001,Hong}. Owing to its high elemental sensitivity and micrometer-scale spatial resolution \cite{DEJONGE400nm}, XRF tomography has become an important tool across a broad range of fields, including biological and biomedical imaging of trace metals in cells and tissues \cite{JakePushie,LinZihan,Zhang2018}, plant and environmental studies of nutrient and contaminant distributions \cite{Kopittke,Naim,Alves}, and materials characterization of heterogeneous systems such as catalysts and geological specimens \cite{Catalyst1-Bossers,Catalyst2-Kalirai,Geology1-Warlo}. Quantitative interpretation of XRF tomographic measurements, however, remains challenging because the measured fluorescence signal is affected by attenuation within the sample.

In XRF tomography, both the incident X-ray beam and the emitted fluorescence photons are attenuated as they propagate through the sample \cite{Schroer_2001,Riviere_2004}. Consequently, the fluorescence signal measured from a given voxel is not simply proportional to its elemental concentration, but is modulated by sample composition, geometry, and the energy-dependent transport of both excitation and emission photons \cite{Mingyuan_2D,Mingyuan_OG,Di_2017}. Inverse Radon-based reconstruction methods are nevertheless commonly used in XRF tomography and can provide useful approximations when attenuation is weak \cite{Gursoy_2015,Hong,Chen_2021,Bergamaschi_2016,Spiers_2022,Lanzirotti_2024}. Their accuracy, however, degrades as self-absorption becomes significant, motivating attenuation-aware measurement models that describe the fluorescence formation process beyond the Radon approximation.

Attenuation-aware XRF tomography has been studied extensively over the past three decades. Early work established the need to model both excitation and fluorescence attenuation during reconstruction and showed that conventional Radon-based formulations become inadequate once self-absorption is substantial \cite{Hogan_1991,Schroer_2001}. Subsequent efforts pursued three broad directions: analytic and semi-analytic inversion schemes based on attenuated projection models \cite{Riviere_2004,Miqueles_2010}; acquisition and reconstruction strategies that incorporate geometry and additional physical constraints \cite{Golosio_2003,Vekemans_2004}; and iterative, model-based, and quantitative reconstruction methods that embed attenuation directly within the reconstruction loop \cite{Riviere_2006,Miqueles_2011,Yang_2012,Mingyuan_OG,Liu_2015,Di_2017,Gursoy_2015,Grafenstein_2023,Huang_2017,Lohff_2025,Shaker_2019}. More recently, data-driven approaches have also been explored for reconstruction and attenuation correction in the measurement domain \cite{Gao_2021,Mengying_2023,Kaphle_2025}. Together, these studies demonstrate that accurate attenuation modeling is essential for quantitative XRF tomography, but many remain centered on specific reconstruction or correction procedures. Comparatively less attention has been given to forward models that are simultaneously attenuation-aware, computationally efficient, differentiable, and reusable across simulation and reconstruction workflows.

Recent developments in scientific machine learning and differentiable physics have increased interest in forward models that can be embedded directly within inverse problems, reconstruction algorithms, and optimization workflows \cite{Wang_2023,Reichstein_2019,Krenn_2022,Karniadakis_2021,Thiyagalingam_2022}. In this setting, physics-based forward models are most useful when they are not only differentiable, but also fast and highly parallelizable, so that both forward simulation and gradient backpropagation can be performed efficiently within large-scale machine-learning and optimization pipelines. \cite{Karniadakis_2021,Azizzadenesheli_2024,Spielberg_2023,Deistler_2025}. XRF tomography stands to benefit directly from this paradigm because quantitative attenuation-aware reconstruction depends on accurate modeling of both excitation and fluorescence transport. We therefore seek an attenuation-aware forward model that is simultaneously physics-based, computationally efficient, and differentiable, so that it can support not only quantitative reconstruction but also simulation and gradient-based inverse problems. Here, we address this need by developing a fluorescence tomography forward model that explicitly accounts for self-absorption, is implemented in modern machine-learning frameworks, and is designed for GPU-native simulation and iterative reconstruction.

In this work, we present a physics-based, differentiable forward model for attenuation-aware XRF tomography. The model reformulates incident-beam attenuation and fluorescence self-absorption as GPU-native tensor operations, including a convolutional formulation of geometry-dependent emission attenuation. This design enables efficient and highly parallelized forward simulation while retaining automatic differentiation, allowing the model to be embedded as a reusable forward and backward component within iterative reconstruction, scientific machine-learning, and gradient-based optimization pipelines. Using synthetic phantoms and experimental \textit{Arabidopsis} seed tomography data, we demonstrate that attenuation-aware modeling improves quantitative recovery and structural reconstruction relative to conventional Radon-based approaches. We further introduce and define the Fluorescence Observability Map, a spatial measure of the fraction of each voxel’s unattenuated fluorescence contribution expected to reach the detector after averaging over the acquisition angles. Because it depends only on the incident- and emission-energy attenuation maps and the acquisition geometry, the map can be evaluated before fluorescence acquisition to identify poorly observable regions and inform experimental design. Together, these results establish a scalable computational engine for simulation, reconstruction, observability analysis, and integration with broader machine-learning workflows in attenuation-aware fluorescence tomography.

\section{Results and Discussion}   
\subsection{Breakdown of the Radon Approximation in X-ray Fluorescence Tomography}

The fluorescence contribution from a given voxel is determined not only by its elemental concentration, but also by attenuation of the incident beam before excitation and self-absorption of the emitted fluorescence photons along their paths to the detector. For an emitting element $s$, the detected voxel-wise fluorescence contribution can be written schematically as
\begin{equation}
I_{\mathrm{d}}^{(s)}
\propto
I_0
A_{\mathrm{in}}
C^{(s)}
P_{\mathrm{out}},
\label{eq:voxel-wise-results}
\end{equation}
where $C^{(s)}$ is the elemental concentration, $A_{\mathrm{in}}$ is the incident-beam transmission factor, and $P_{\mathrm{out}}$ is the fluorescence transmission factor that accounts for self-absorption between the emitting voxel and the detector. Both $A_{\mathrm{in}}$ and $P_{\mathrm{out}}$ are defined independently for every voxel and projection angle. In addition, $P_{\mathrm{out}}$ depends on the fluorescence emission energy and detector geometry. The measured signal at a given scan position is obtained by summing these spatially and angularly weighted voxel contributions along the incident-beam path. The complete path-dependent formulation and its derivation are provided in the Methods section.

\begin{figure}[h]
\includegraphics[width=\textwidth]{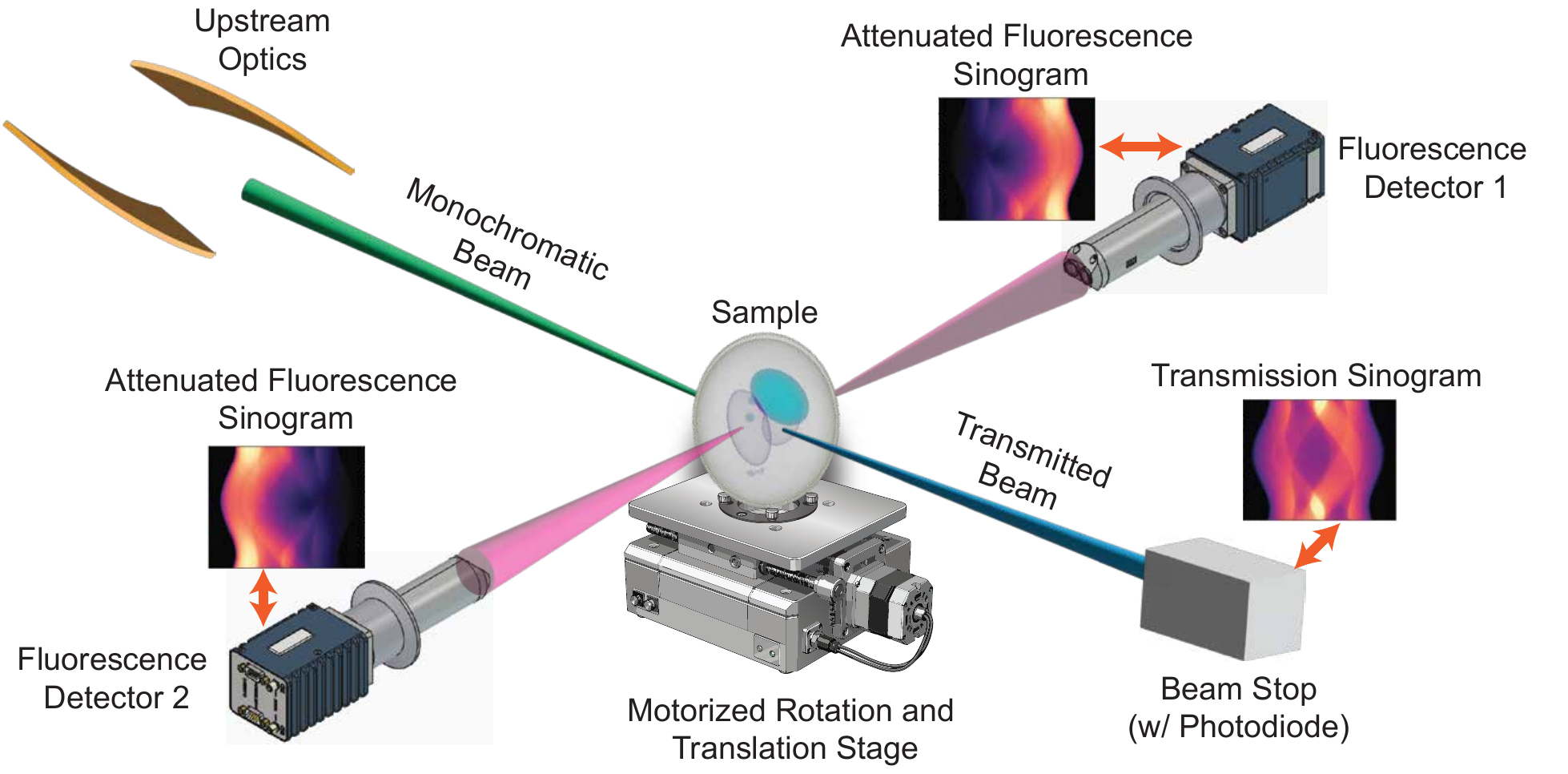}
\caption{\label{fig:setup} 
\textbf{X-ray fluorescence tomography acquisition geometry.}
A focused monochromatic X-ray beam is raster scanned across the sample at a sequence of projection angles. A downstream photodiode records the transmitted X-ray intensity for reconstruction of the attenuation map at the incident energy, while energy-dispersive detectors collect characteristic fluorescence photons emitted from the sample. The measured fluorescence at each scan position is the sum of contributions from voxels intersected by the incident beam, with each contribution weighted by the incident-beam transmission factor and the fluorescence transmission factor along the corresponding voxel-to-detector path. Repetition over scan positions and projection angles produces the transmission and elemental fluorescence sinograms used for attenuation-aware reconstruction.
}
\end{figure}

Fig. ~\ref{fig:setup} summarizes the X-ray fluorescence tomography acquisition geometry. At each projection angle, the sample is raster scanned through a focused monochromatic X-ray beam. A downstream photodiode records the transmitted intensity, while energy-dispersive detectors collect the emitted fluorescence photons. Repeating these measurements over scan positions and projection angles produces the transmission and elemental fluorescence sinograms used for tomographic reconstruction.

\begin{figure}[h]
\includegraphics[width=\textwidth]{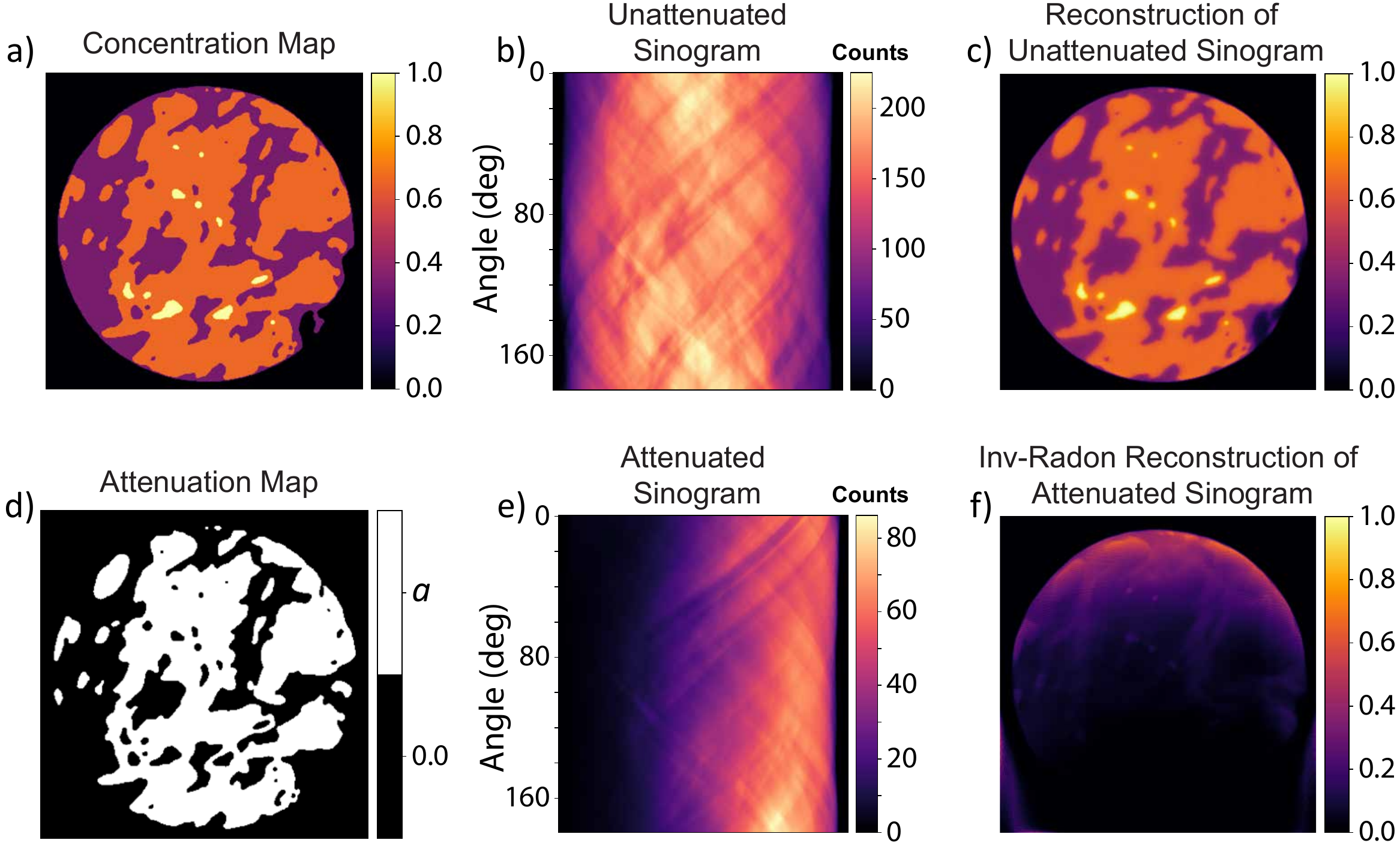}
\caption{\label{fig:radoninv}
\textbf{Breakdown of the Radon approximation in X-ray fluorescence tomography.}
(a) Ground-truth elemental concentration distribution derived from a two-dimensional shale phantom.
(b) Unattenuated fluorescence sinogram generated using the Radon transform.
(c) Reconstruction of the unattenuated sinogram using an iterative method with an unattenuated Radon forward model.
(d) Spatial support used to construct the synthetic attenuation maps. Constant values $a_i$ and $a_e$ are assigned within this support to define the attenuation maps at the incident and fluorescence emission energies, respectively.
(e) Attenuation-dependent fluorescence sinogram for $(a_i,a_e)=(0.005,0.02)$, incorporating both incident-beam attenuation and fluorescence self-absorption.
(f) Reconstruction of the attenuation-dependent sinogram using the same unattenuated Radon forward model as in panel (c). Although the Radon model accurately reconstructs data generated without attenuation, it produces substantial intensity underestimation and spatial artifacts when applied to attenuation-dependent fluorescence measurements.
}
\end{figure}

In the weak-attenuation limit, the incident-beam and fluorescence transmission factors remain close to unity throughout the reconstruction domain and exhibit negligible spatial and angular variation. Under these conditions, the voxel weighting introduced by $A_{\mathrm{in}}$ and $P_{\mathrm{out}}$ can be neglected, and each fluorescence projection is approximated as a line integral of the elemental concentration. The resulting measurement model therefore approaches the conventional Radon transform.

We illustrate this limiting case using a two-dimensional shale phantom derived from synchrotron micro-CT measurements acquired at the TOMCAT beamline of the Swiss Light Source. \cite{xyang, TomoBank} Figs. ~\ref{fig:radoninv}(a-c) show the ground-truth elemental concentration distribution, the corresponding unattenuated sinogram, and its reconstruction using an iterative method with an unattenuated Radon forward model, respectively. In this case, the assumed reconstruction model is consistent with the measurement-generation process, and the principal structural features of the phantom are recovered.

To investigate the breakdown of this approximation, we construct synthetic attenuation maps using the morphology of the shale phantom. A binary attenuation support is first generated from the phantom structure, and all pixels within this support are assigned a constant attenuation coefficient. Separate constant attenuation parameters, denoted by $a_i$ and $a_e$, are used to construct the attenuation maps at the incident and fluorescence emission energies, respectively. These parameters correspond to the dimensionless quantity $\mu .\Delta l$, where $\mu$ is the linear attenuation coefficient and $\Delta l$ is the voxel path length. Since $\mu$ has units of inverse length and $\Delta l$ has units of length, both $a_i$ and $a_e$ are dimensionless. Consequently, each attenuation map is parameterized by a single dimensionless value within the nonzero support of the phantom.

For the remainder of the manuscript, each attenuation condition is identified by the ordered pair ($a_i$, $a_e$), where $a_i$ and $a_e$ denote the dimensionless attenuation parameters ($\mu\Delta l$) assigned to the incident- and emission-energy attenuation maps, respectively. This notation is used consistently for both the synthetic and experimental studies, providing a compact description of the attenuation condition independent of the underlying sample geometry or voxel size. The quantities $a_i$ and $a_e$ may also be interpreted as the optical depth accumulated across a single voxel at the incident and fluorescence energies, respectively.

For the representative condition $(a_i,a_e)=(0.005,0.02)$, the resulting fluorescence sinogram is shown in Fig.~\ref{fig:radoninv}(e). Relative to the unattenuated sinogram, the measured intensity is reduced in a strongly position- and angle-dependent manner. This variation arises because both the incident path length to a voxel and the fluorescence path length from that voxel to the detector change with sample position and projection angle. Consequently, self-absorption does not produce a uniform reduction in signal, but instead modifies the spatial and angular weighting of the elemental concentration within the measured projections.

Reconstructing this attenuation-dependent sinogram using the same unattenuated Radon forward model produces substantial intensity underestimation and spatial artifacts, as shown in Fig.~\ref{fig:radoninv}(f). This comparison isolates the effect of forward-model mismatch: the Radon model accurately describes measurements generated without attenuation, but becomes inadequate when the detected fluorescence is governed by spatially varying incident-beam attenuation and fluorescence self-absorption. Because these effects alter the measurement-formation process itself, they cannot generally be corrected through a global intensity rescaling. These results motivate a forward model that explicitly evaluates both the incident-beam and fluorescence transmission factors for every voxel and projection angle.

\subsection{Physics-Based Differentiable Forward Model}

The attenuation-aware measurement model introduced in Eq.~\ref{eq:voxel-wise-results} requires the incident-beam and fluorescence transmission factors to be evaluated for every voxel and projection angle. A direct implementation would independently evaluate the incident and emission paths associated with each voxel, resulting in substantial computational cost. Here, these path-dependent calculations are reformulated as batched tensor operations that preserve the underlying attenuation physics while enabling efficient execution and automatic differentiation on modern GPU architectures.

\begin{figure}[h]
\includegraphics[width=\textwidth]{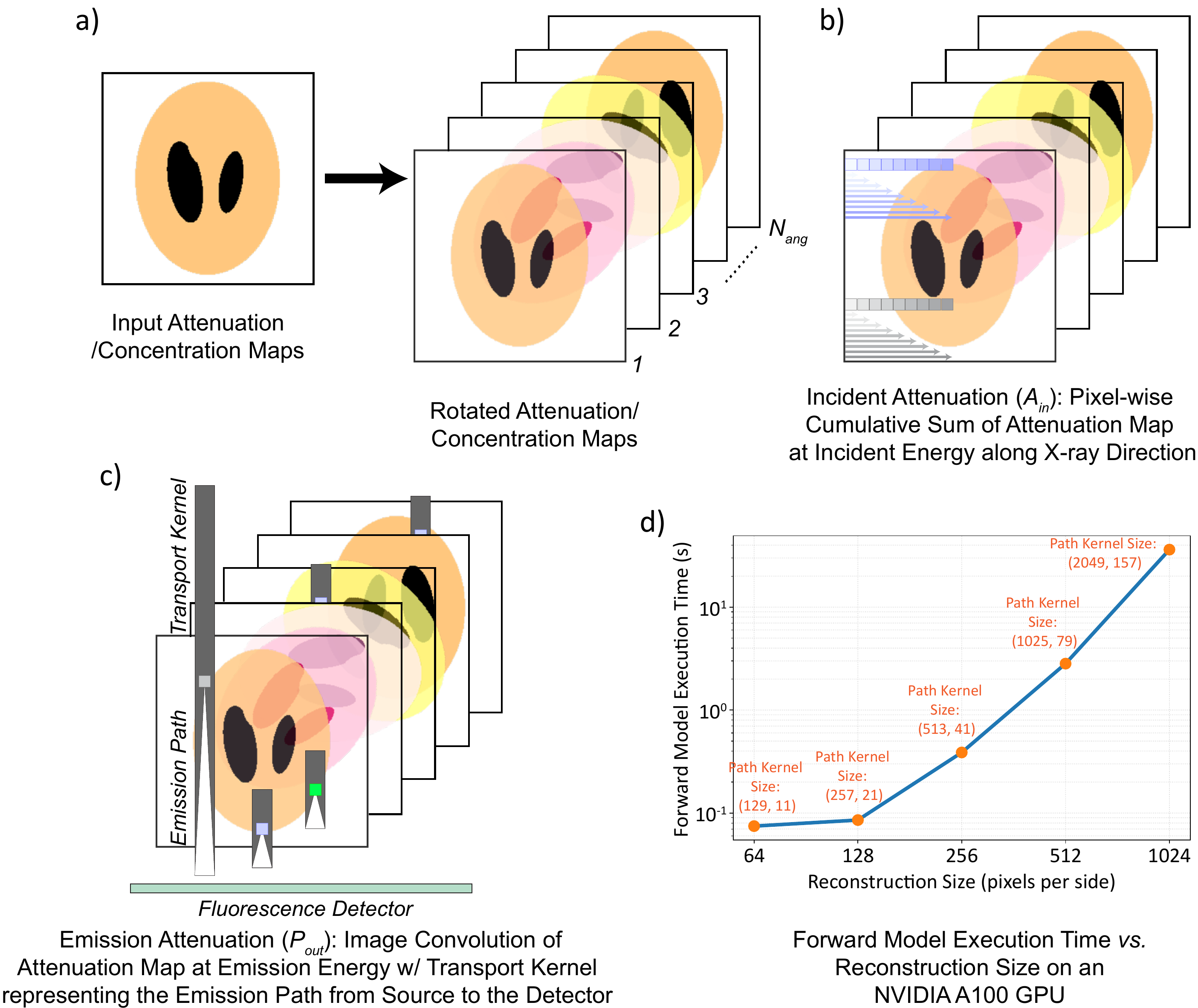}
\caption{\label{fig:fwdmdl}
\textbf{Tensor formulation and computational performance of the attenuation-aware forward model.}
(a) Rotation and batching of the concentration and attenuation maps into the projection coordinate system.
(b) Evaluation of the incident-beam transmission factor by cumulative summation along the beam direction.
(c) Evaluation of the fluorescence transmission factor by convolution with a detector-specific transport kernel.
(d) Forward-model execution time (log-scale) as a function of reconstruction size on an NVIDIA A100 GPU. Marker labels indicate the corresponding transport-kernel dimensions.
}
\end{figure}

The forward model takes as input an elemental concentration map, $C$, attenuation maps at the incident and fluorescence emission energies, $\mu_i$ and $\mu_e$, and the acquisition geometry. It returns the predicted attenuation-dependent fluorescence sinogram. The overall sequence of tensor operations is summarized schematically in Fig.~\ref{fig:fwdmdl}.

For a reconstruction domain of size $H\times W$ and $N_{\mathrm{ang}}$ projection angles, the concentration and attenuation maps are first rotated into the projection coordinate system and stacked into tensors of size ($N_{\mathrm{ang}}\times H\times W$). A schematic of this rotation and angular batching operation is shown in Fig.~\ref{fig:fwdmdl}(a). Processing all projection angles as a single tensor batch allows the subsequent attenuation calculations to be evaluated in parallel. The rotation also aligns the incident-beam direction with a fixed X-ray incident axis for every projection angle, reducing the incident-path calculation to a cumulative sum along that axis.

Let $\widetilde{\mu}_i(\theta)$ denote the incident-energy attenuation map after rotation by projection angle $\theta$. The accumulated incident optical depth is evaluated as
\begin{equation}
\tau_{\mathrm{in}}(\theta)
=
\operatorname{cumsum}
\left[
\widetilde{\mu}_i(\theta)\Delta l
\right],
\label{eq:incident_optical_depth}
\end{equation}
where the cumulative sum is taken along the incident-beam direction. The corresponding incident-beam transmission factor is then obtained through the Beer-Lambert law:
\begin{equation}
A_{\mathrm{in}}(\theta)
=
\exp
\left[
-\tau_{\mathrm{in}}(\theta)
\right].
\label{eq:incident_tensor}
\end{equation}
The cumulative-sum formulation of the incident attenuation calculation is illustrated schematically in Fig.~\ref{fig:fwdmdl}(b). Equations~\ref{eq:incident_optical_depth} and \ref{eq:incident_tensor} evaluate $A_{\mathrm{in}}$ simultaneously for all voxels and projection angles using a cumulative sum followed by an element-wise exponential operation.

The fluorescence transmission factor is more challenging because fluorescence emitted from each voxel can reach a finite-area detector through a family of trajectories rather than a single emission ray. For a given emitting voxel, these trajectories span a triangular region whose vertex lies at the emission point and whose base spans the active detector area; the detector-integrated transmission depends on the weighted attenuation along this family of paths. 

The fluorescence self-absorption calculation is reformulated using a detector-specific transport kernel, $K_{\mathrm{out}}$, whose nonzero entries represent the effective path-length weights ($m_p$ in Eq.~\ref{eq:detect}) associated with the family of emission trajectories subtended by the detector. The kernel dimensions and weights are determined solely by the detector geometry and acquisition configuration. Convolution of this kernel with the rotated emission-energy attenuation map evaluates the detector-weighted optical depth for every emitting voxel, as illustrated in Fig.~\ref{fig:fwdmdl}(c). This reformulation replaces independent voxel-to-detector path evaluations with batched convolution using a detector-specific transport kernel.

Let $\widetilde{\mu}_e(\theta)$ denote the attenuation map at the fluorescence emission energy after rotation by projection angle $\theta$. The accumulated fluorescence optical depth is evaluated through a padded convolutional operation:
\begin{equation}
\tau_{\mathrm{out}}(\theta)
=
\widetilde{\mu}_e(\theta)
*
K_{\mathrm{out}},
\label{eq:emission_optical_depth}
\end{equation}
where $*$ denotes the convolutional transport operation. The kernel dimensions are chosen to represent the complete detector-facing path region for the reconstruction domain. Padding preserves the spatial dimensions of the attenuation tensor while truncating kernel contributions when portions of the translated path region extend beyond the reconstruction boundary. The fluorescence transmission factor is then obtained from
\begin{equation}
P_{\mathrm{out}}(\theta)
=
\exp
\left[
-\tau_{\mathrm{out}}(\theta)
\right].
\label{eq:emission_tensor}
\end{equation}

The rotated concentration tensor is then weighted by the two transmission factors according to
\begin{equation}
C_{\mathrm{weighted}}(\theta)
=
\widetilde{C}(\theta)
\odot
A_{\mathrm{in}}(\theta)
\odot
P_{\mathrm{out}}(\theta),
\label{eq:weighted_concentration}
\end{equation}
where $\odot$ denotes element-wise multiplication. The predicted fluorescence projection is subsequently obtained by summing $C_{\mathrm{weighted}}(\theta)$ along the incident-beam direction:
\begin{equation}
S(\theta)
=
\sum_{\mathrm{beam}}
C_{\mathrm{weighted}}(\theta)\Delta l.
\label{eq:forward_sinogram}
\end{equation}
Repeating this operation over the batched projection angles produces the complete predicted fluorescence sinogram.

The resulting forward model is composed entirely of differentiable tensor primitives: batched image rotations, cumulative sums, element-wise transformations, convolution, and projection sums. In particular, the detector-specific transport kernel replaces independent voxel-to-detector path evaluations with a batched convolutional operation while retaining spatially varying fluorescence self-absorption. These operations are implemented using optimized routines in modern machine-learning frameworks, enabling highly parallel forward evaluation on GPUs. Automatic differentiation is retained through the complete measurement calculation, allowing gradients to propagate from a sinogram-domain objective through the forward model to the concentration distribution or other upstream components of a larger machine-learning pipeline.

Figure~\ref{fig:fwdmdl}(d) summarizes the computational performance of the complete forward model. The model was evaluated on an NVIDIA A100 GPU for square reconstruction domains ranging from $64\times64$ to $1024\times1024$ pixels. Execution time increases with both reconstruction size and the dimensions of the corresponding detector-specific transport kernel. For a $512\times512$ reconstruction, a single forward evaluation requires approximately \SI{3}{\second} under the acquisition and benchmarking conditions specified in the Methods section, demonstrating the feasibility of repeated forward-model evaluation within iterative reconstruction and gradient-based optimization workflows.

\subsection{Validation on Synthetic Models}

To evaluate the proposed forward model under controlled conditions, we use the synthetic shale phantom introduced in Fig.~\ref{fig:radoninv}. The phantom provides a known elemental concentration distribution, while attenuation at the incident and fluorescence emission energies is varied independently using the dimensionless parameters $a_i$ and $a_e$, respectively. As defined above, each parameter represents the per-voxel optical depth $\mu\Delta l$ assigned within the nonzero support of the corresponding attenuation map. Varying the pair $(a_i,a_e)$ therefore enables systematic investigation of the effects of incident-beam attenuation and fluorescence self-absorption on measurement formation and reconstruction.

For reconstruction, the proposed forward model is embedded within the GANrec framework \cite{xyang} by replacing its conventional Radon model with the attenuation-aware fluorescence model. GANrec is used here as a representative model-based iterative reconstruction method; the forward model itself is algorithm-independent and can be incorporated into other optimization-based approaches, including maximum-likelihood expectation maximization (MLEM). Further implementation details are provided in the Methods section.

We next introduce a new physics-based quantity, termed the Fluorescence Observability Map (FOM), to estimate how strongly fluorescence generated at each voxel is represented in the measured data. For a voxel at position $(x,y)$ and projection angle $\theta$, the product $A_{\mathrm{in}}(\theta,x,y)
P_{\mathrm{out}}(\theta,x,y)$ gives the fraction of its unattenuated fluorescence contribution that remains after incident-beam attenuation and fluorescence self-absorption. Averaging this quantity over the acquired projection angles defines the FOM:
\begin{equation}
\mathcal{O}(x,y)
=
\frac{1}{N_{\mathrm{ang}}}
\sum_{\theta}
A_{\mathrm{in}}(\theta,x,y)
P_{\mathrm{out}}(\theta,x,y).
\label{eq:fom}
\end{equation}
The FOM therefore provides a spatial map of the expected measurement sensitivity to fluorescence generated at each voxel. In the absence of attenuation, $\mathcal{O}(x,y)=1$, whereas lower values identify regions whose fluorescence contributions are strongly suppressed across the acquisition angles and are therefore weakly represented in the measured sinogram.

The FOM is not itself a reconstruction-quality metric. Reconstruction performance additionally depends on measurement noise, model mismatch, regularization, and the reconstruction algorithm. Instead, the FOM isolates the sensitivity imposed by attenuation physics and acquisition geometry, allowing reconstruction failures caused by an inadequate forward model to be distinguished from those associated with intrinsically poor measurement observability.

Because the FOM depends only on the attenuation maps and acquisition geometry, it can be estimated before raster-scanned fluorescence acquisition when the required attenuation fields are available. Full-field X-ray CT provides a practical route for obtaining these maps rapidly before the substantially slower point-by-point fluorescence scan. Where required, attenuation maps at the fluorescence emission energies can be estimated from the CT-derived map using an appropriate energy-dependent attenuation model. The FOM can therefore support experimental planning by identifying poorly observable regions, comparing detector configurations, and assessing the expected information content of a proposed measurement.

\begin{figure}[h]
\includegraphics[width=\textwidth]{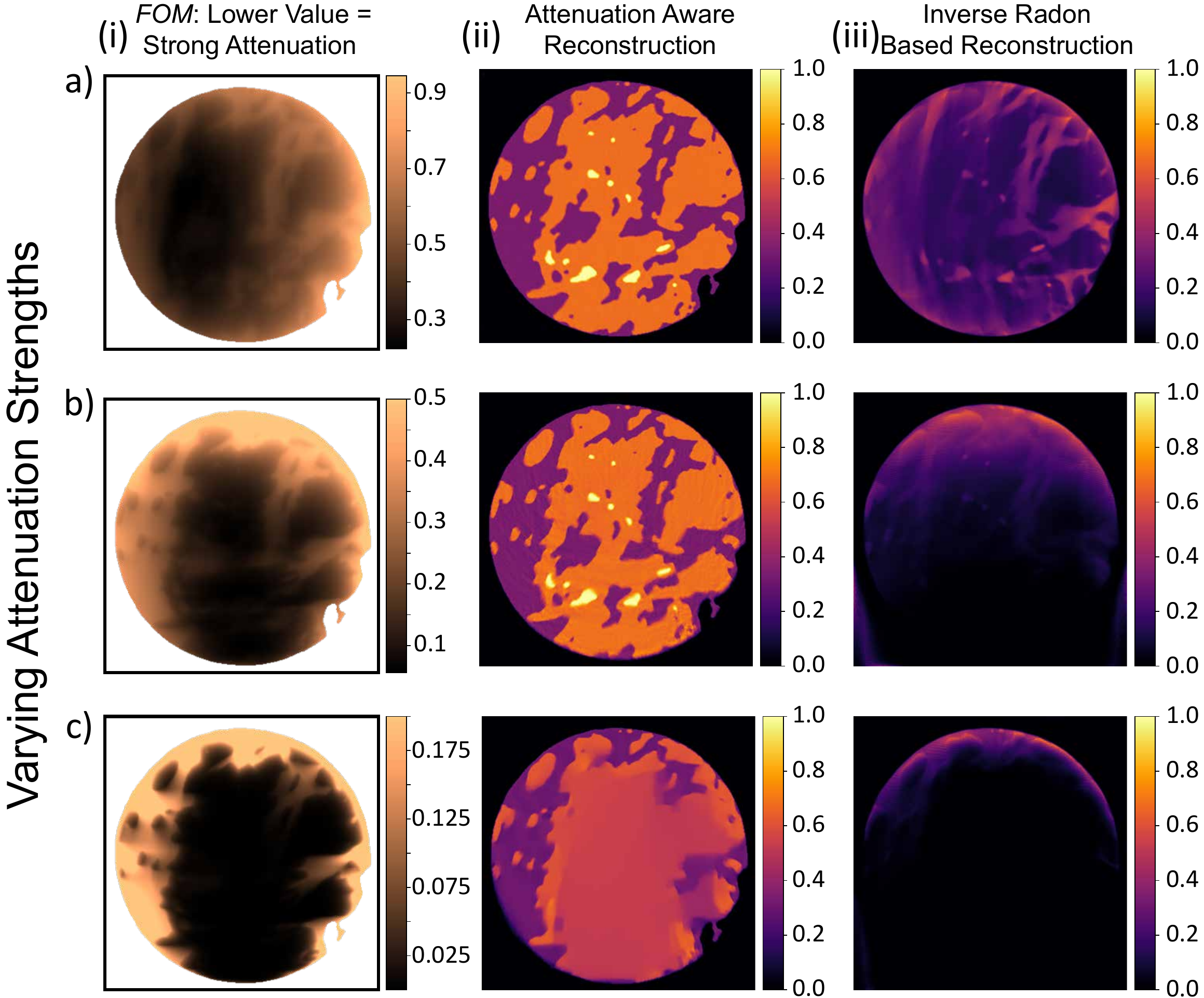}
\caption{\label{fig:shepp}
\textbf{Fluorescence observability and attenuation-aware reconstruction under varying attenuation conditions.}
Columns (i)-(iii) show the Fluorescence Observability Map (FOM), the reconstruction obtained using the proposed attenuation-aware forward model, and the reconstruction obtained using an unattenuated Radon forward model, respectively. Rows (a)-(c) correspond to $(a_i,a_e)=(0.01,0.001)$, $(0.005,0.02)$, and $(0.005,0.09)$. Lower FOM values indicate regions whose fluorescence contributions are more strongly suppressed by incident-beam attenuation and fluorescence self-absorption over the acquired projection angles.
}
\end{figure}

Figure~\ref{fig:shepp} compares the FOM and reconstruction performance under three representative attenuation conditions. For each condition, column (i) shows the FOM, while columns (ii) and (iii) show reconstructions obtained using the attenuation-aware forward model and an unattenuated Radon model, respectively.

In the incident-attenuation-dominated case shown in Fig.~\ref{fig:shepp}(a), with $(a_i,a_e)=(0.01,0.001)$, the FOM remains above approximately 0.25 throughout the sample. Although the measured fluorescence intensity is reduced, a substantial fraction of the unattenuated signal remains represented in the data. The conventional inverse Radon-based reconstruction nevertheless begins to underestimate concentrations in the sample interior as the Radon approximation breaks down. By contrast, GANrec using the proposed attenuation-aware forward model accurately recovers the ground-truth concentration distribution, showing that attenuation-induced signal suppression can be accurately modeled under these conditions when the relevant transport physics is included in the forward model.

A different behavior emerges when self-absorption is increased to $(a_i,a_e)=(0.005,0.02)$, as shown in Fig.~\ref{fig:shepp}(b). The observability becomes strongly position dependent, and some regions retain less than $10\%$ of their unattenuated fluorescence contribution. This spatially varying suppression leads to concentration underestimation and loss of structural features in the inverse Radon-based reconstruction. The attenuation-aware reconstruction recovers the concentration distribution substantially more accurately, including low-observability regions and sharp structural boundaries.

At the strongest self-absorption level considered, $(a_i,a_e)=(0.005,0.09)$ in Fig.~\ref{fig:shepp}(c), the FOM falls below approximately $5\%$ across much of the sample. The inverse Radon-based reconstruction then fails almost entirely, producing strong attenuation artifacts and missing structures. The proposed reconstruction remains more robust, although recovery of deeply attenuated features also begins to deteriorate. In this regime, the inverse problem becomes increasingly ill-conditioned because only a small contribution from these regions is retained in the measured data, making the reconstruction more sensitive to noise, model mismatch, and optimization constraints. The FOM therefore helps distinguish errors caused primarily by an inadequate forward model from those associated with limited measurement sensitivity.

To facilitate reproducibility and further exploration, the synthetic experiments presented in this section are accompanied by a Jupyter notebook that allows systematic variation of attenuation parameters, acquisition geometry, and reconstruction settings.

\subsection{Experimental Reconstructions}

We next apply the proposed attenuation-aware forward model to experimental X-ray fluorescence tomography measurements acquired from wild-type \textit{Arabidopsis} seeds. Elemental XRF tomography provides a direct means of visualizing three-dimensional metal distributions in biological specimens, where these distributions reflect both physiological function and genetic regulation. In \textit{Arabidopsis} seeds, calcium (Ca) is primarily associated with the seed coat, whereas iron (Fe) and Manganese (Mn) are concentrated in more localized cellular structures \cite{kim_arabidopsis_2006}. These distributions are regulated by plant genotype and metal homeostasis mechanisms that balance nutrient availability against toxicity from over-accumulation \cite{kim_arabidopsis_2006,chu_arabidopsis_2017,huang_metal_2024}. The present dataset therefore provides a biologically relevant experimental demonstration of the attenuation-aware framework.

\begin{figure}[h]
\centering
\includegraphics[width=\textwidth]{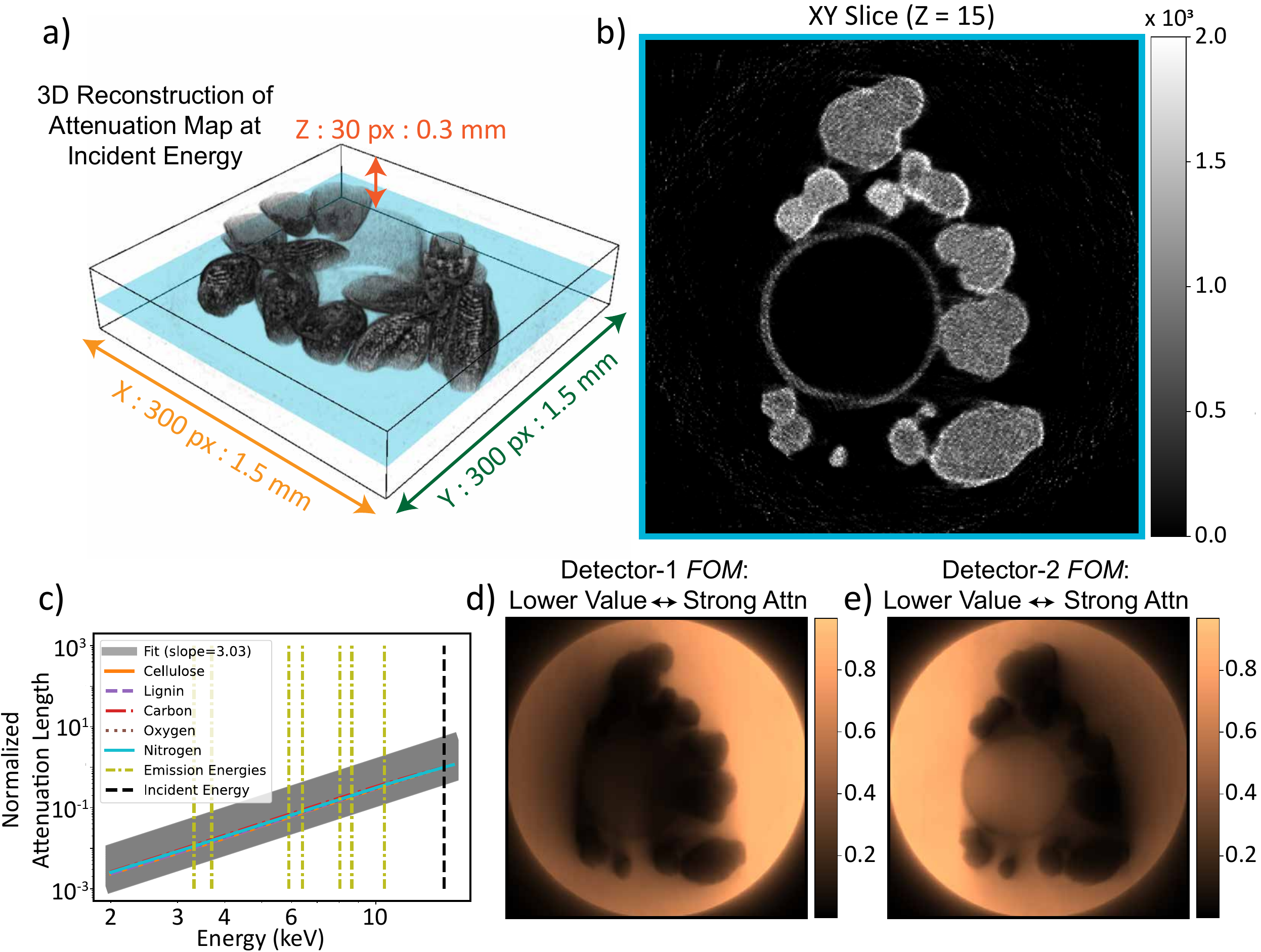}
\caption{\label{fig:exp1}
\textbf{Experimental attenuation maps and fluorescence observability in \textit{Arabidopsis} seeds.}
(a) Three-dimensional dimensionless attenuation map reconstructed from transmission measurements at the incident X-ray energy.
(b) Representative central $XY$ slice of the reconstructed attenuation volume, showing cross sections through multiple seeds.
(c) Energy dependence of the attenuation lengths of carbon, oxygen, nitrogen, cellulose, and lignin, normalized by their values at the incident X-ray energy. Vertical dashed lines indicate the incident X-ray energy and the fluorescence emission energies used in the experimental measurements.
(d,e) Fluorescence Observability Maps computed for Ca emission using the two detector geometries. The opposing detector positions provide complementary sensitivity over the acquired $180^\circ$ rotation range while revealing regions with intrinsically low observability.
}
\end{figure}

Application of the proposed forward model requires attenuation maps at both the incident X-ray energy and the fluorescence emission energies of the reconstructed elements. The incident-energy attenuation map is reconstructed from transmission measurements recorded by a photodiode integrated into the downstream beamstop using a conventional Radon reconstruction. Figures~\ref{fig:exp1}(a,b) show the reconstructed three-dimensional attenuation map and a representative central $XY$ slice through the \textit{Arabidopsis} seeds, respectively. Consistent with the synthetic studies, the attenuation maps are represented by the dimensionless quantity $\mu\Delta l$, where $\mu$ is the linear attenuation coefficient and $\Delta l$ is the voxel path length. This provides a common attenuation convention for the synthetic and experimental datasets used throughout this work. The transverse directions are sampled on a $300\times300$ grid with a pixel size of \SI{5}{\micro\meter}, while the rotation-axis direction is sampled over 30 sections separated by \SI{10}{\micro\meter}.

Transmission measurements are acquired only at the incident X-ray energy, requiring attenuation maps at the fluorescence emission energies to be estimated from the reconstructed incident-energy attenuation map. Measuring transmission separately at each fluorescence energy would substantially increase acquisition time and is not practical for routine XRF tomography. For the present dataset, we assume that attenuation is dominated by the organic seed matrix, while the inorganic emitting elements are sparsely distributed. Under this approximation, the spatial structure of the attenuation field is governed primarily by the bulk organic material, and its energy dependence can be estimated from representative constituents of the seed matrix.

Figure~\ref{fig:exp1}(c) shows the normalized attenuation lengths of carbon, oxygen, nitrogen, cellulose, and lignin over the energy range spanning the incident X-ray energy and the fluorescence emission energies considered in this work. The attenuation lengths are normalized by their values at the incident energy to facilitate comparison of their energy dependence. Despite differences in their absolute attenuation lengths, all five materials exhibit an approximately linear dependence in log-log space over the relevant energy range, consistent with photoelectric absorption-dominated attenuation. The fitted slopes are nearly identical, with a representative value of 3.03. The attenuation length therefore scales approximately as $E^{3.03}$, corresponding to an attenuation coefficient that scales as $E^{-3.03}$. Because the reconstructed incident-energy attenuation map already captures sample-specific spatial variations in composition and density, this common energy dependence is used to estimate the corresponding attenuation maps at the fluorescence emission energies.

The resulting incident- and emission-energy attenuation maps provide the inputs required by the proposed forward model to evaluate the Fluorescence Observability Map for the experimental geometry. Figures~\ref{fig:exp1}(d,e) show the resulting Ca observability maps for the two detector positions used in the experiment. Fluorescence generated on the detector-facing side of the sample undergoes less self-absorption than fluorescence originating deeper within the sample. Consequently, a single detector does not provide equivalent sensitivity to both sides of the sample over a $180^\circ$ rotation range, unlike conventional transmission CT. The two opposing detectors provide complementary observability, with each preferentially sampling the side of the sample facing that detector. Nevertheless, the central regions remain weakly observable for Ca because its low-energy fluorescence photons undergo substantial self-absorption.

The same attenuation-aware forward model used to compute the Fluorescence Observability Maps is subsequently incorporated into the iterative reconstruction framework without modification.

\begin{figure}[htbp]
    \centering
    \includegraphics[width=0.85\textwidth]{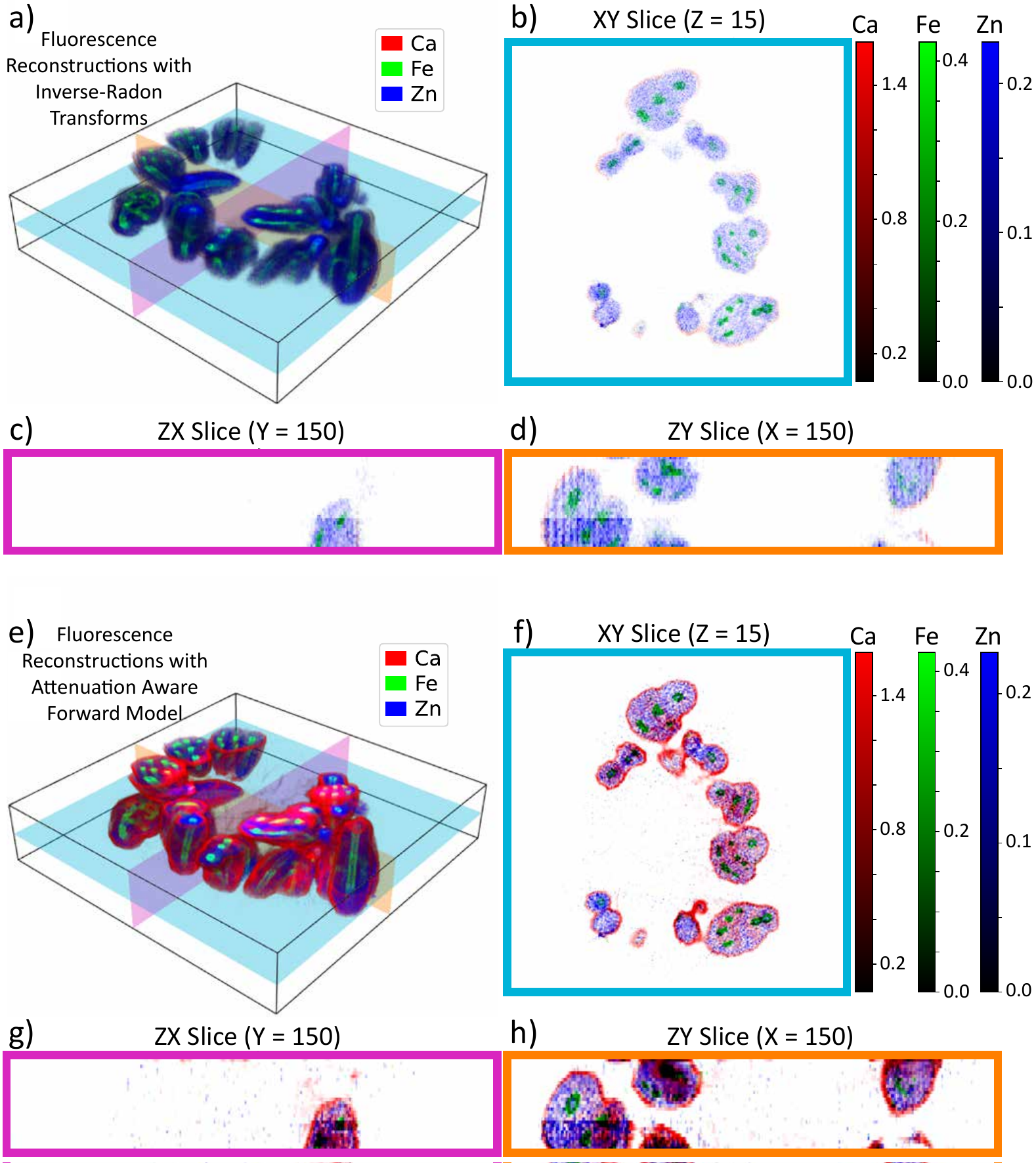}
    \caption{\textbf{Experimental fluorescence tomography reconstruction of
    \textit{Arabidopsis} seeds.}
    (a-d) Reconstructions obtained using an unattenuated Radon forward model.
    (e-h) Reconstructions obtained using the proposed attenuation-aware forward model within the same iterative reconstruction framework.
    Ca, Fe, and Zn are displayed as RGB channels. Panels (a,e) show volume renderings, while panels (b-d) and (f-h) show representative orthogonal slices. Identical intensity limits are used for both reconstruction methods.
    }
    \label{fig:exp}
\end{figure}

Figure~\ref{fig:exp} compares experimental fluorescence tomography reconstructions of Ca, Fe, and Zn in wild-type \textit{Arabidopsis} seeds. These elements span a broad range of fluorescence emission energies and therefore experience markedly different degrees of self-absorption. Panels~\ref{fig:exp}(a-d) show reconstructions obtained using an unattenuated Radon forward model, whereas panels~\ref{fig:exp}(e-h) use the proposed attenuation-aware forward model within the iterative reconstruction framework. All reconstructions are displayed using identical intensity limits to enable direct comparison of reconstructed intensities and spatial features.

The effect of attenuation-aware modeling depends strongly on fluorescence emission energy. For the higher-energy Fe and Zn fluorescence lines, the Radon-model and attenuation-aware reconstructions recover similar spatial distributions. In these cases, accounting for attenuation primarily increases the reconstructed intensities, consistent with the comparatively high fluorescence observability expected for these elements. When sufficient fluorescence reaches the detectors, the dominant effect of the forward model is therefore to correct attenuation-induced underestimation of elemental concentration.

The difference is more pronounced for Ca, whose lower-energy fluorescence photons undergo substantially stronger self-absorption. In the Radon-model reconstruction, the Ca signal is strongly underestimated and interior features are poorly recovered. In contrast, the attenuation-aware reconstruction produces a more complete Ca distribution, recovering interior features that are strongly suppressed in the Radon-based reconstruction. This behavior is consistent with the Ca observability maps in Figs.~\ref{fig:exp1}(d,e), which show reduced sensitivity in the sample interior, and with the synthetic attenuation studies in Fig.~\ref{fig:shepp}, where low observability is associated with feature loss in Radon-model reconstructions.

These experimental results demonstrate that the proposed forward model improves fluorescence tomography reconstruction in two complementary regimes. For elements with moderate attenuation and relatively high observability, it corrects attenuation-induced underestimation of reconstructed intensities. For low-energy fluorescence lines with strong self-absorption, accounting for spatially varying signal suppression also improves structural recovery. Together, these results show that the same differentiable forward model developed and validated on synthetic models transfers directly to experimental XRF tomography, improving both quantitative recovery and structural reconstruction while providing a physics-based measure for interpreting reconstruction performance in real samples.

\section{Conclusion}
We developed a physics-based, differentiable forward model for attenuation-aware X-ray fluorescence tomography that models both incident-beam attenuation and fluorescence self-absorption. The measurement process is expressed through GPU-native tensor operations: cumulative summation for incident attenuation and convolution with a detector-specific transport kernel for fluorescence self-absorption. This formulation enables efficient forward evaluation and automatic differentiation within modern machine-learning and optimization pipelines. Synthetic studies showed that attenuation transforms fluorescence projections from simple line integrals into spatially, angularly, and energy-dependent weighted measurements, causing substantial errors when reconstructed with an unattenuated Radon model. Incorporating the proposed forward model markedly improved recovery across a range of attenuation regimes.

We also introduced the Fluorescence Observability Map, which quantifies the fraction of each voxel's fluorescence contribution expected to remain represented in the measured data. The FOM separates limitations caused by forward-model mismatch from those imposed by intrinsically weak measurement sensitivity. At very low FOM values, the corresponding regions are only weakly represented in the sinogram, making recovery ill-conditioned and sensitive to noise, model mismatch, and reconstruction priors. Such losses cannot be corrected reliably by changing the reconstruction algorithm alone. Because the FOM depends only on attenuation maps and acquisition geometry, it can be evaluated before raster-scanned fluorescence acquisition using attenuation fields obtained from rapid full-field CT. It can therefore guide experimental redesign through detector placement, sample orientation, incident-energy selection, sample preparation, and feasibility assessment.

The same forward model was applied without modification to experimental \textit{Arabidopsis} seed tomography. For higher-energy Fe and Zn fluorescence, attenuation-aware modeling primarily corrected intensity underestimation, whereas for strongly self-absorbed Ca fluorescence it also improved recovery of interior structure. These results demonstrate transfer from controlled synthetic studies to experimental synchrotron measurements.

The present formulation assumes that attenuation fields at the fluorescence emission energies are known or can be estimated. For the \textit{Arabidopsis} dataset, they were obtained by scaling the incident-energy attenuation map using the common energy dependence of the dominant low-$Z$ constituents. The framework could be extended to heterogeneous materials through composition-dependent attenuation maps, joint concentration-and-attenuation reconstruction, or iterative updating of the attenuation field. Computationally, future implementations could exploit the sparsity of the transport kernels, reduce padding overhead, or use Fourier-domain convolution for large kernels. Overall, the framework provides a general computational engine for attenuation-aware XRF simulation, reconstruction, observability analysis, experimental design, and integration with scientific machine-learning workflows.

\section{Methods}

\subsection{X-ray fluorescence measurement model}

The X-ray fluorescence signal recorded from a voxel can be written as the product of a local emission term and a detection term that accounts for self-absorption of the emitted fluorescence along its path to the detector. Following the standard attenuation-aware formulation, the detected signal from a voxel is expressed as
\begin{equation}
I_d = \varepsilon \, \zeta,
\label{eq:ems&detect}
\end{equation}
where $\varepsilon$ denotes the local fluorescence emission and $\zeta$ denotes the attenuation factor associated with transport of the emitted fluorescence to the detector.

For voxel $(i,j,k)$ and element $s$, the local fluorescence emission is proportional to the incident X-ray intensity at the voxel and the elemental concentration:
\begin{equation}
\varepsilon_{i,j,k}^{(s)} \propto I_{i,j,k} C_{i,j,k}^{(s)},
\label{eq:ems}
\end{equation}
where $I_{i,j,k}$ is the incident X-ray intensity and $C_{i,j,k}^{(s)}$ is the concentration of emitting element $s$ at voxel $(i,j,k)$.

The incident intensity is attenuated along the beam path according to the Beer-Lambert law:
\begin{equation}
I_{i,j,k}
=
I_0
\exp\left(
-\sum_{p\in \mathcal{P}_{i,j,k}^{\mathrm{inc}}}
\mu_{p}^{(i)} \Delta l
\right),
\label{eq:beer}
\end{equation}
where $I_0$ is the incident beam intensity, $\mu_{p}^{(i)}$ is the attenuation coefficient at the incident X-ray energy for voxel $p$, $\Delta l$ is the voxel path length along the incident beam direction, and $\mathcal{P}_{i,j,k}^{\mathrm{inc}}$ denotes the set of voxels intersected by the incident beam before reaching voxel $(i,j,k)$.

Following emission, the fluorescence photons undergo self-absorption along their path from the emitting voxel to the detector. The corresponding detection term is written as
\begin{equation}
\zeta_{i,j,k}^{(s)}
\propto
\exp\left(
-\sum_{p\in \mathcal{P}_{i,j,k}^{\mathrm{ems}}}
\mu_{p}^{(e,s)} m_p \Delta l
\right),
\label{eq:detect}
\end{equation}
where $\mu_{p}^{(e,s)}$ is the attenuation coefficient at the fluorescence emission energy of element $s$, $m_p$ accounts for the effective path-length contribution of voxel $p$ along the emission trajectory, and $\mathcal{P}_{i,j,k}^{\mathrm{ems}}$ denotes the set of voxels intersected along the corresponding voxel-to-detector path.

Substituting Eqs.~\ref{eq:ems}-\ref{eq:detect} into Eq.~\ref{eq:ems&detect} yields the voxel-wise fluorescence measurement model:
\begin{equation}
I_{d,i,j,k}^{(s)}
\propto
I_0
\exp\left(
-\sum_{p\in \mathcal{P}_{i,j,k}^{\mathrm{inc}}}
\mu_{p}^{(i)} \Delta l
\right)
C_{i,j,k}^{(s)}
\exp\left(
-\sum_{p\in \mathcal{P}_{i,j,k}^{\mathrm{ems}}}
\mu_{p}^{(e,s)} m_p \Delta l
\right).
\label{eq:voxel-wise}
\end{equation}

This expression forms the basis of attenuation-aware XRF forward modeling. The underlying formulation has been described previously in detail \cite{Mingyuan_OG}; here, we adopt it as the starting point for our implementation. In practice, evaluating Eq.~\ref{eq:voxel-wise} requires computing geometry-dependent attenuation sums along both the incident and emission paths for every voxel and projection angle. Efficient evaluation of these terms is the central computational challenge addressed by the forward model described in the Results and Discussion section.

\subsection{Sample preparation}

The wild-type \textit{Arabidopsis} seeds used in this study were provided by Dr. John Shanklin's group in the Biology Department at Brookhaven National Laboratory. The seeds were attached to a \SI{0.5}{\milli\meter}-diameter Kapton tube (VWR, part \#MFLX95820-04) using Duco Cement diluted in acetone. The adhesive was allowed to dry in air for at least one hour before measurement to ensure that the seeds remained securely attached.

\subsection{X-ray fluorescence data acquisition}

The fluorescence tomography measurements were performed at the LiX beamline at NSLS-II using the scanning imaging configuration described previously \cite{yang_scanning_2022,yang_tomo_2024}. Two silicon drift detectors manufactured by RaySpec (Buckinghamshire, UK) were positioned on opposite sides of the sample for X-ray fluorescence collection. Each detector contained two \SI{65}{\milli\meter\squared} detection elements and had a nominal working distance of \SI{60}{\milli\meter}. Signals from the detectors were processed using Xspress3 Mini readout electronics from Quantum Detectors (Oxford, UK).

The tomographic dataset contained 75 projection angles. Linear scans were acquired with a step size of \SI{5}{\micro\meter} and an XRF detector dwell time of \SI{0.03}{\second} per scan position. Adjacent tomographic sections along the rotation axis were separated by \SI{10}{\micro\meter}.

\subsection{Integration with model-based reconstruction}

To demonstrate the applicability of the proposed forward model within an iterative reconstruction setting, we employ the GANrec framework, a physics-informed reconstruction method that incorporates an explicit forward model within the optimization loop.\cite{xyang} In GANrec, a generator produces a candidate concentration distribution, which is subsequently passed through the forward model to generate a predicted fluorescence sinogram. Reconstruction proceeds by iteratively updating the generator parameters to minimize the discrepancy between the predicted and measured sinograms while maintaining consistency with the underlying measurement physics.

GANrec was originally developed for computed tomography using the Radon transform as its forward model. In this work, the conventional Radon model is replaced with the proposed attenuation-aware fluorescence forward model, enabling reconstruction that accounts for both incident attenuation and fluorescence self-absorption. This integration is made possible by the computational formulation introduced in the Results and Discussion section: the forward model is sufficiently efficient to be evaluated at every optimization iteration while remaining fully differentiable, allowing gradients to propagate through the complete measurement process during backpropagation.

Although GANrec is used here to demonstrate the proposed framework, the forward model itself is independent of the reconstruction algorithm and can be integrated into other optimization-based, statistical, or machine-learning approaches that rely on differentiable forward models.

\section{Data Availability}

\section{Code Availability}

\bibliography{aipsamp}

\providecommand{\noopsort}[1]{}\providecommand{\singleletter}[1]{#1}%
\begin{thebibliography}{52}%
\makeatletter
\providecommand \@ifxundefined [1]{%
 \@ifx{#1\undefined}
}%
\providecommand \@ifnum [1]{%
 \ifnum #1\expandafter \@firstoftwo
 \else \expandafter \@secondoftwo
 \fi
}%
\providecommand \@ifx [1]{%
 \ifx #1\expandafter \@firstoftwo
 \else \expandafter \@secondoftwo
 \fi
}%
\providecommand \natexlab [1]{#1}%
\providecommand \enquote  [1]{``#1''}%
\providecommand \bibnamefont  [1]{#1}%
\providecommand \bibfnamefont [1]{#1}%
\providecommand \citenamefont [1]{#1}%
\providecommand \href@noop [0]{\@secondoftwo}%
\providecommand \href [0]{\begingroup \@sanitize@url \@href}%
\providecommand \@href[1]{\@@startlink{#1}\@@href}%
\providecommand \@@href[1]{\endgroup#1\@@endlink}%
\providecommand \@sanitize@url [0]{\catcode `\\12\catcode `\$12\catcode `\&12\catcode `\#12\catcode `\^12\catcode `\_12\catcode `\%12\relax}%
\providecommand \@@startlink[1]{}%
\providecommand \@@endlink[0]{}%
\providecommand \url  [0]{\begingroup\@sanitize@url \@url }%
\providecommand \@url [1]{\endgroup\@href {#1}{\urlprefix }}%
\providecommand \urlprefix  [0]{URL }%
\providecommand \Eprint [0]{\href }%
\providecommand \doibase [0]{http://dx.doi.org/}%
\providecommand \selectlanguage [0]{\@gobble}%
\providecommand \bibinfo  [0]{\@secondoftwo}%
\providecommand \bibfield  [0]{\@secondoftwo}%
\providecommand \translation [1]{[#1]}%
\providecommand \BibitemOpen [0]{}%
\providecommand \bibitemStop [0]{}%
\providecommand \bibitemNoStop [0]{.\EOS\space}%
\providecommand \EOS [0]{\spacefactor3000\relax}%
\providecommand \BibitemShut  [1]{\csname bibitem#1\endcsname}%
\let\auto@bib@innerbib\@empty
\bibitem [{\citenamefont {{de Jonge}}\ and\ \citenamefont {Vogt}(2010)}]{DEJONGEReview}%
  \BibitemOpen
  \bibfield  {author} {\bibinfo {author} {\bibfnamefont {M.~D.}\ \bibnamefont {{de Jonge}}}\ and\ \bibinfo {author} {\bibfnamefont {S.}~\bibnamefont {Vogt}},\ }\bibfield  {title} {\enquote {\bibinfo {title} {Hard x-ray fluorescence tomography—an emerging tool for structural visualization},}\ }\href {\doibase https://doi.org/10.1016/j.sbi.2010.09.002} {\bibfield  {journal} {\bibinfo  {journal} {Current Opinion in Structural Biology}\ }\textbf {\bibinfo {volume} {20}},\ \bibinfo {pages} {606--614} (\bibinfo {year} {2010})}\BibitemShut {NoStop}%
\bibitem [{\citenamefont {de~Jonge}\ \emph {et~al.}(2010)\citenamefont {de~Jonge}, \citenamefont {Holzner}, \citenamefont {Baines}, \citenamefont {Twining}, \citenamefont {Ignatyev}, \citenamefont {Diaz}, \citenamefont {Howard}, \citenamefont {Legnini}, \citenamefont {Miceli}, \citenamefont {McNulty}, \citenamefont {Jacobsen},\ and\ \citenamefont {Vogt}}]{DEJONGE400nm}%
  \BibitemOpen
  \bibfield  {author} {\bibinfo {author} {\bibfnamefont {M.~D.}\ \bibnamefont {de~Jonge}}, \bibinfo {author} {\bibfnamefont {C.}~\bibnamefont {Holzner}}, \bibinfo {author} {\bibfnamefont {S.~B.}\ \bibnamefont {Baines}}, \bibinfo {author} {\bibfnamefont {B.~S.}\ \bibnamefont {Twining}}, \bibinfo {author} {\bibfnamefont {K.}~\bibnamefont {Ignatyev}}, \bibinfo {author} {\bibfnamefont {J.}~\bibnamefont {Diaz}}, \bibinfo {author} {\bibfnamefont {D.~L.}\ \bibnamefont {Howard}}, \bibinfo {author} {\bibfnamefont {D.}~\bibnamefont {Legnini}}, \bibinfo {author} {\bibfnamefont {A.}~\bibnamefont {Miceli}}, \bibinfo {author} {\bibfnamefont {I.}~\bibnamefont {McNulty}}, \bibinfo {author} {\bibfnamefont {C.~J.}\ \bibnamefont {Jacobsen}}, \ and\ \bibinfo {author} {\bibfnamefont {S.}~\bibnamefont {Vogt}},\ }\bibfield  {title} {\enquote {\bibinfo {title} {Quantitative 3d elemental microtomography of <i>cyclotella meneghiniana</i> at 400-nm resolution},}\ }\href {\doibase 10.1073/pnas.1001469107} {\bibfield  {journal} {\bibinfo
   {journal} {Proceedings of the National Academy of Sciences}\ }\textbf {\bibinfo {volume} {107}},\ \bibinfo {pages} {15676--15680} (\bibinfo {year} {2010})},\ \Eprint {http://arxiv.org/abs/https://www.pnas.org/doi/pdf/10.1073/pnas.1001469107} {https://www.pnas.org/doi/pdf/10.1073/pnas.1001469107} \BibitemShut {NoStop}%
\bibitem [{\citenamefont {Schroer}(2001)}]{Schroer_2001}%
  \BibitemOpen
  \bibfield  {author} {\bibinfo {author} {\bibfnamefont {C.~G.}\ \bibnamefont {Schroer}},\ }\bibfield  {title} {\enquote {\bibinfo {title} {Reconstructing x-ray fluorescence microtomograms},}\ }\href {\doibase 10.1063/1.1402643} {\bibfield  {journal} {\bibinfo  {journal} {Applied Physics Letters}\ }\textbf {\bibinfo {volume} {79}},\ \bibinfo {pages} {1912--1914} (\bibinfo {year} {2001})}\BibitemShut {NoStop}%
\bibitem [{\citenamefont {Hong}, \citenamefont {Chen},\ and\ \citenamefont {Jacobsen}(2015)}]{Hong}%
  \BibitemOpen
  \bibfield  {author} {\bibinfo {author} {\bibfnamefont {Y.~P.}\ \bibnamefont {Hong}}, \bibinfo {author} {\bibfnamefont {S.}~\bibnamefont {Chen}}, \ and\ \bibinfo {author} {\bibfnamefont {C.}~\bibnamefont {Jacobsen}},\ }\bibfield  {title} {\enquote {\bibinfo {title} {{A new workflow for x-ray fluorescence tomography: MAPStoTomoPy}},}\ }in\ \href {\doibase 10.1117/12.2194162} {\emph {\bibinfo {booktitle} {X-Ray Nanoimaging: Instruments and Methods II}}},\ Vol.\ \bibinfo {volume} {9592},\ \bibinfo {editor} {edited by\ \bibinfo {editor} {\bibfnamefont {B.}~\bibnamefont {Lai}}},\ \bibinfo {organization} {International Society for Optics and Photonics}\ (\bibinfo  {publisher} {SPIE},\ \bibinfo {year} {2015})\ p.\ \bibinfo {pages} {95920W}\BibitemShut {NoStop}%
\bibitem [{\citenamefont {Pushie}\ \emph {et~al.}(2022)\citenamefont {Pushie}, \citenamefont {Sylvain}, \citenamefont {Hou}, \citenamefont {Hackett}, \citenamefont {Kelly},\ and\ \citenamefont {Webb}}]{JakePushie}%
  \BibitemOpen
  \bibfield  {author} {\bibinfo {author} {\bibfnamefont {M.~J.}\ \bibnamefont {Pushie}}, \bibinfo {author} {\bibfnamefont {N.~J.}\ \bibnamefont {Sylvain}}, \bibinfo {author} {\bibfnamefont {H.}~\bibnamefont {Hou}}, \bibinfo {author} {\bibfnamefont {M.~J.}\ \bibnamefont {Hackett}}, \bibinfo {author} {\bibfnamefont {M.~E.}\ \bibnamefont {Kelly}}, \ and\ \bibinfo {author} {\bibfnamefont {S.~M.}\ \bibnamefont {Webb}},\ }\bibfield  {title} {\enquote {\bibinfo {title} {X-ray fluorescence microscopy methods for biological tissues},}\ }\href {\doibase 10.1093/mtomcs/mfac032} {\bibfield  {journal} {\bibinfo  {journal} {Metallomics}\ }\textbf {\bibinfo {volume} {14}},\ \bibinfo {pages} {mfac032} (\bibinfo {year} {2022})},\ \Eprint {http://arxiv.org/abs/https://academic.oup.com/metallomics/article-pdf/14/6/mfac032/56487126/mfac032.pdf} {https://academic.oup.com/metallomics/article-pdf/14/6/mfac032/56487126/mfac032.pdf} \BibitemShut {NoStop}%
\bibitem [{\citenamefont {Lin}\ \emph {et~al.}(2024)\citenamefont {Lin}, \citenamefont {Zhang}, \citenamefont {Nandi}, \citenamefont {Lin}, \citenamefont {Wang}, \citenamefont {Chu}, \citenamefont {Paape}, \citenamefont {Yang}, \citenamefont {Xiao},\ and\ \citenamefont {Liu}}]{LinZihan}%
  \BibitemOpen
  \bibfield  {author} {\bibinfo {author} {\bibfnamefont {Z.}~\bibnamefont {Lin}}, \bibinfo {author} {\bibfnamefont {X.}~\bibnamefont {Zhang}}, \bibinfo {author} {\bibfnamefont {P.}~\bibnamefont {Nandi}}, \bibinfo {author} {\bibfnamefont {Y.}~\bibnamefont {Lin}}, \bibinfo {author} {\bibfnamefont {L.}~\bibnamefont {Wang}}, \bibinfo {author} {\bibfnamefont {Y.~S.}\ \bibnamefont {Chu}}, \bibinfo {author} {\bibfnamefont {T.}~\bibnamefont {Paape}}, \bibinfo {author} {\bibfnamefont {Y.}~\bibnamefont {Yang}}, \bibinfo {author} {\bibfnamefont {X.}~\bibnamefont {Xiao}}, \ and\ \bibinfo {author} {\bibfnamefont {Q.}~\bibnamefont {Liu}},\ }\bibfield  {title} {\enquote {\bibinfo {title} {Correlative single-cell hard x-ray computed tomography and x-ray fluorescence imaging},}\ }\href {\doibase 10.1038/s42003-024-05950-y} {\bibfield  {journal} {\bibinfo  {journal} {Communications Biology}\ }\textbf {\bibinfo {volume} {7}},\ \bibinfo {pages} {280} (\bibinfo {year} {2024})}\BibitemShut {NoStop}%
\bibitem [{\citenamefont {Zhang}\ \emph {et~al.}(2018)\citenamefont {Zhang}, \citenamefont {Li}, \citenamefont {Sultanbawa},\ and\ \citenamefont {Xu}}]{Zhang2018}%
  \BibitemOpen
  \bibfield  {author} {\bibinfo {author} {\bibfnamefont {R.}~\bibnamefont {Zhang}}, \bibinfo {author} {\bibfnamefont {L.}~\bibnamefont {Li}}, \bibinfo {author} {\bibfnamefont {Y.}~\bibnamefont {Sultanbawa}}, \ and\ \bibinfo {author} {\bibfnamefont {Z.~P.}\ \bibnamefont {Xu}},\ }\bibfield  {title} {\enquote {\bibinfo {title} {X-ray fluorescence imaging of metals and metalloids in biological systems},}\ }\href@noop {} {\bibfield  {journal} {\bibinfo  {journal} {Am J Nucl Med Mol Imaging}\ }\textbf {\bibinfo {volume} {8}},\ \bibinfo {pages} {169--188} (\bibinfo {year} {2018})}\BibitemShut {NoStop}%
\bibitem [{\citenamefont {Kopittke}\ \emph {et~al.}(2018)\citenamefont {Kopittke}, \citenamefont {Punshon}, \citenamefont {Paterson}, \citenamefont {Tappero}, \citenamefont {Wang}, \citenamefont {Blamey}, \citenamefont {van~der Ent},\ and\ \citenamefont {Lombi}}]{Kopittke}%
  \BibitemOpen
  \bibfield  {author} {\bibinfo {author} {\bibfnamefont {P.~M.}\ \bibnamefont {Kopittke}}, \bibinfo {author} {\bibfnamefont {T.}~\bibnamefont {Punshon}}, \bibinfo {author} {\bibfnamefont {D.~J.}\ \bibnamefont {Paterson}}, \bibinfo {author} {\bibfnamefont {R.~V.}\ \bibnamefont {Tappero}}, \bibinfo {author} {\bibfnamefont {P.}~\bibnamefont {Wang}}, \bibinfo {author} {\bibfnamefont {F.~P.~C.}\ \bibnamefont {Blamey}}, \bibinfo {author} {\bibfnamefont {A.}~\bibnamefont {van~der Ent}}, \ and\ \bibinfo {author} {\bibfnamefont {E.}~\bibnamefont {Lombi}},\ }\bibfield  {title} {\enquote {\bibinfo {title} {Synchrotron-based x-ray fluorescence microscopy as a technique for imaging of elements in plants},}\ }\href@noop {} {\bibfield  {journal} {\bibinfo  {journal} {Plant Physiol}\ }\textbf {\bibinfo {volume} {178}},\ \bibinfo {pages} {507--523} (\bibinfo {year} {2018})}\BibitemShut {NoStop}%
\bibitem [{\citenamefont {Naim}\ \emph {et~al.}(2021)\citenamefont {Naim}, \citenamefont {Khambatta}, \citenamefont {Sanglard}, \citenamefont {Sauzier}, \citenamefont {Reinhardt}, \citenamefont {Paterson}, \citenamefont {Zerihun}, \citenamefont {Hackett},\ and\ \citenamefont {Gibberd}}]{Naim}%
  \BibitemOpen
  \bibfield  {author} {\bibinfo {author} {\bibfnamefont {F.}~\bibnamefont {Naim}}, \bibinfo {author} {\bibfnamefont {K.}~\bibnamefont {Khambatta}}, \bibinfo {author} {\bibfnamefont {L.~M. V.~P.}\ \bibnamefont {Sanglard}}, \bibinfo {author} {\bibfnamefont {G.}~\bibnamefont {Sauzier}}, \bibinfo {author} {\bibfnamefont {J.}~\bibnamefont {Reinhardt}}, \bibinfo {author} {\bibfnamefont {D.~J.}\ \bibnamefont {Paterson}}, \bibinfo {author} {\bibfnamefont {A.}~\bibnamefont {Zerihun}}, \bibinfo {author} {\bibfnamefont {M.~J.}\ \bibnamefont {Hackett}}, \ and\ \bibinfo {author} {\bibfnamefont {M.~R.}\ \bibnamefont {Gibberd}},\ }\bibfield  {title} {\enquote {\bibinfo {title} {Synchrotron x-ray fluorescence microscopy-enabled elemental mapping illuminates the 'battle for nutrients' between plant and pathogen},}\ }\href@noop {} {\bibfield  {journal} {\bibinfo  {journal} {J Exp Bot}\ }\textbf {\bibinfo {volume} {72}},\ \bibinfo {pages} {2757--2768} (\bibinfo {year} {2021})}\BibitemShut {NoStop}%
\bibitem [{\citenamefont {Alves}\ \emph {et~al.}(2021)\citenamefont {Alves}, \citenamefont {{Ortega Rodriguez}}, \citenamefont {de~Azevedo~Rocha}, \citenamefont {Vergütz}, \citenamefont {{Santini Junior}}, \citenamefont {Hesterberg}, \citenamefont {Pessenda}, \citenamefont {Tomazello-Filho},\ and\ \citenamefont {da~Costa}}]{Alves}%
  \BibitemOpen
  \bibfield  {author} {\bibinfo {author} {\bibfnamefont {E.~E.~N.}\ \bibnamefont {Alves}}, \bibinfo {author} {\bibfnamefont {D.~R.}\ \bibnamefont {{Ortega Rodriguez}}}, \bibinfo {author} {\bibfnamefont {P.}~\bibnamefont {de~Azevedo~Rocha}}, \bibinfo {author} {\bibfnamefont {L.}~\bibnamefont {Vergütz}}, \bibinfo {author} {\bibfnamefont {L.}~\bibnamefont {{Santini Junior}}}, \bibinfo {author} {\bibfnamefont {D.}~\bibnamefont {Hesterberg}}, \bibinfo {author} {\bibfnamefont {L.~C.~R.}\ \bibnamefont {Pessenda}}, \bibinfo {author} {\bibfnamefont {M.}~\bibnamefont {Tomazello-Filho}}, \ and\ \bibinfo {author} {\bibfnamefont {L.~M.}\ \bibnamefont {da~Costa}},\ }\bibfield  {title} {\enquote {\bibinfo {title} {Synchrotron-based x-ray microscopy for assessing elements distribution and speciation in mangrove tree-rings},}\ }\href {\doibase https://doi.org/10.1016/j.rechem.2021.100121} {\bibfield  {journal} {\bibinfo  {journal} {Results in Chemistry}\ }\textbf {\bibinfo {volume} {3}},\ \bibinfo {pages} {100121} (\bibinfo
  {year} {2021})}\BibitemShut {NoStop}%
\bibitem [{\citenamefont {Bossers}\ \emph {et~al.}(2020)\citenamefont {Bossers}, \citenamefont {Valadian}, \citenamefont {Zanoni}, \citenamefont {Smeets}, \citenamefont {Friederichs}, \citenamefont {Garrevoet}, \citenamefont {Meirer},\ and\ \citenamefont {Weckhuysen}}]{Catalyst1-Bossers}%
  \BibitemOpen
  \bibfield  {author} {\bibinfo {author} {\bibfnamefont {K.~W.}\ \bibnamefont {Bossers}}, \bibinfo {author} {\bibfnamefont {R.}~\bibnamefont {Valadian}}, \bibinfo {author} {\bibfnamefont {S.}~\bibnamefont {Zanoni}}, \bibinfo {author} {\bibfnamefont {R.}~\bibnamefont {Smeets}}, \bibinfo {author} {\bibfnamefont {N.}~\bibnamefont {Friederichs}}, \bibinfo {author} {\bibfnamefont {J.}~\bibnamefont {Garrevoet}}, \bibinfo {author} {\bibfnamefont {F.}~\bibnamefont {Meirer}}, \ and\ \bibinfo {author} {\bibfnamefont {B.~M.}\ \bibnamefont {Weckhuysen}},\ }\bibfield  {title} {\enquote {\bibinfo {title} {Correlated x-ray ptychography and fluorescence nano-tomography on the fragmentation behavior of an individual catalyst particle during the early stages of olefin polymerization},}\ }\href {\doibase 10.1021/jacs.9b13485} {\bibfield  {journal} {\bibinfo  {journal} {Journal of the American Chemical Society}\ }\textbf {\bibinfo {volume} {142}},\ \bibinfo {pages} {3691--3695} (\bibinfo {year} {2020})}\BibitemShut {NoStop}%
\bibitem [{\citenamefont {Kalirai}\ \emph {et~al.}(2015)\citenamefont {Kalirai}, \citenamefont {Boesenberg}, \citenamefont {Falkenberg}, \citenamefont {Meirer},\ and\ \citenamefont {Weckhuysen}}]{Catalyst2-Kalirai}%
  \BibitemOpen
  \bibfield  {author} {\bibinfo {author} {\bibfnamefont {S.}~\bibnamefont {Kalirai}}, \bibinfo {author} {\bibfnamefont {U.}~\bibnamefont {Boesenberg}}, \bibinfo {author} {\bibfnamefont {G.}~\bibnamefont {Falkenberg}}, \bibinfo {author} {\bibfnamefont {F.}~\bibnamefont {Meirer}}, \ and\ \bibinfo {author} {\bibfnamefont {B.~M.}\ \bibnamefont {Weckhuysen}},\ }\bibfield  {title} {\enquote {\bibinfo {title} {X-ray fluorescence tomography of aged fluid-catalytic-cracking catalyst particles reveals insight into metal deposition processes},}\ }\href {\doibase https://doi.org/10.1002/cctc.201500710} {\bibfield  {journal} {\bibinfo  {journal} {ChemCatChem}\ }\textbf {\bibinfo {volume} {7}},\ \bibinfo {pages} {3674--3682} (\bibinfo {year} {2015})},\ \Eprint {http://arxiv.org/abs/https://chemistry-europe.onlinelibrary.wiley.com/doi/pdf/10.1002/cctc.201500710} {https://chemistry-europe.onlinelibrary.wiley.com/doi/pdf/10.1002/cctc.201500710} \BibitemShut {NoStop}%
\bibitem [{\citenamefont {Warlo}\ \emph {et~al.}(2022)\citenamefont {Warlo}, \citenamefont {Bark}, \citenamefont {Wanhainen}, \citenamefont {McElroy}, \citenamefont {Björling},\ and\ \citenamefont {Johansson}}]{Geology1-Warlo}%
  \BibitemOpen
  \bibfield  {author} {\bibinfo {author} {\bibfnamefont {M.}~\bibnamefont {Warlo}}, \bibinfo {author} {\bibfnamefont {G.}~\bibnamefont {Bark}}, \bibinfo {author} {\bibfnamefont {C.}~\bibnamefont {Wanhainen}}, \bibinfo {author} {\bibfnamefont {I.}~\bibnamefont {McElroy}}, \bibinfo {author} {\bibfnamefont {A.}~\bibnamefont {Björling}}, \ and\ \bibinfo {author} {\bibfnamefont {U.}~\bibnamefont {Johansson}},\ }\bibfield  {title} {\enquote {\bibinfo {title} {Extreme-resolution synchrotron x-ray fluorescence mapping of ore samples},}\ }\href {\doibase https://doi.org/10.1016/j.oregeorev.2021.104620} {\bibfield  {journal} {\bibinfo  {journal} {Ore Geology Reviews}\ }\textbf {\bibinfo {volume} {140}},\ \bibinfo {pages} {104620} (\bibinfo {year} {2022})}\BibitemShut {NoStop}%
\bibitem [{\citenamefont {Rivière}(2004)}]{Riviere_2004}%
  \BibitemOpen
  \bibfield  {author} {\bibinfo {author} {\bibfnamefont {P.~J.~L.}\ \bibnamefont {Rivière}},\ }\bibfield  {title} {\enquote {\bibinfo {title} {Approximate analytic reconstruction in x-ray fluorescence computed tomography},}\ }\href {\doibase 10.1088/0031-9155/49/11/019} {\bibfield  {journal} {\bibinfo  {journal} {Physics in Medicine \& Biology}\ }\textbf {\bibinfo {volume} {49}},\ \bibinfo {pages} {2391} (\bibinfo {year} {2004})}\BibitemShut {NoStop}%
\bibitem [{\citenamefont {Ge}\ \emph {et~al.}(2023)\citenamefont {Ge}, \citenamefont {Yan}, \citenamefont {Huang},\ and\ \citenamefont {Chu}}]{Mingyuan_2D}%
  \BibitemOpen
  \bibfield  {author} {\bibinfo {author} {\bibfnamefont {M.}~\bibnamefont {Ge}}, \bibinfo {author} {\bibfnamefont {H.}~\bibnamefont {Yan}}, \bibinfo {author} {\bibfnamefont {X.}~\bibnamefont {Huang}}, \ and\ \bibinfo {author} {\bibfnamefont {Y.~S.}\ \bibnamefont {Chu}},\ }\bibfield  {title} {\enquote {\bibinfo {title} {Self-absorption correction on 2d x-ray fluorescence maps},}\ }\href {\doibase 10.1038/s41598-023-33383-w} {\bibfield  {journal} {\bibinfo  {journal} {Scientific Reports}\ }\textbf {\bibinfo {volume} {13}},\ \bibinfo {pages} {7271} (\bibinfo {year} {2023})}\BibitemShut {NoStop}%
\bibitem [{\citenamefont {Ge}\ \emph {et~al.}(2022)\citenamefont {Ge}, \citenamefont {Huang}, \citenamefont {Yan}, \citenamefont {Gursoy}, \citenamefont {Meng}, \citenamefont {Zhang}, \citenamefont {Ghose}, \citenamefont {Chiu}, \citenamefont {Brinkman},\ and\ \citenamefont {Chu}}]{Mingyuan_OG}%
  \BibitemOpen
  \bibfield  {author} {\bibinfo {author} {\bibfnamefont {M.}~\bibnamefont {Ge}}, \bibinfo {author} {\bibfnamefont {X.}~\bibnamefont {Huang}}, \bibinfo {author} {\bibfnamefont {H.}~\bibnamefont {Yan}}, \bibinfo {author} {\bibfnamefont {D.}~\bibnamefont {Gursoy}}, \bibinfo {author} {\bibfnamefont {Y.}~\bibnamefont {Meng}}, \bibinfo {author} {\bibfnamefont {J.}~\bibnamefont {Zhang}}, \bibinfo {author} {\bibfnamefont {S.}~\bibnamefont {Ghose}}, \bibinfo {author} {\bibfnamefont {W.~K.~S.}\ \bibnamefont {Chiu}}, \bibinfo {author} {\bibfnamefont {K.~S.}\ \bibnamefont {Brinkman}}, \ and\ \bibinfo {author} {\bibfnamefont {Y.~S.}\ \bibnamefont {Chu}},\ }\bibfield  {title} {\enquote {\bibinfo {title} {Three-dimensional imaging of grain boundaries via quantitative fluorescence x-ray tomography analysis},}\ }\href {\doibase 10.1038/s43246-022-00259-x} {\bibfield  {journal} {\bibinfo  {journal} {Communications Materials}\ }\textbf {\bibinfo {volume} {3}},\ \bibinfo {pages} {37} (\bibinfo {year} {2022})}\BibitemShut
  {NoStop}%
\bibitem [{\citenamefont {Di}\ \emph {et~al.}(2017)\citenamefont {Di}, \citenamefont {Chen}, \citenamefont {Hong}, \citenamefont {Jacobsen}, \citenamefont {Leyffer},\ and\ \citenamefont {Wild}}]{Di_2017}%
  \BibitemOpen
  \bibfield  {author} {\bibinfo {author} {\bibfnamefont {Z.~W.}\ \bibnamefont {Di}}, \bibinfo {author} {\bibfnamefont {S.}~\bibnamefont {Chen}}, \bibinfo {author} {\bibfnamefont {Y.~P.}\ \bibnamefont {Hong}}, \bibinfo {author} {\bibfnamefont {C.}~\bibnamefont {Jacobsen}}, \bibinfo {author} {\bibfnamefont {S.}~\bibnamefont {Leyffer}}, \ and\ \bibinfo {author} {\bibfnamefont {S.~M.}\ \bibnamefont {Wild}},\ }\bibfield  {title} {\enquote {\bibinfo {title} {Joint reconstruction of x-ray fluorescence and transmission tomography},}\ }\href@noop {} {\bibfield  {journal} {\bibinfo  {journal} {Opt Express}\ }\textbf {\bibinfo {volume} {25}},\ \bibinfo {pages} {13107--13124} (\bibinfo {year} {2017})}\BibitemShut {NoStop}%
\bibitem [{\citenamefont {G\"{u}rsoy}\ \emph {et~al.}(2015)\citenamefont {G\"{u}rsoy}, \citenamefont {Bi\c{c}er}, \citenamefont {Lanzirotti}, \citenamefont {Newville},\ and\ \citenamefont {Carlo}}]{Gursoy_2015}%
  \BibitemOpen
  \bibfield  {author} {\bibinfo {author} {\bibfnamefont {D.}~\bibnamefont {G\"{u}rsoy}}, \bibinfo {author} {\bibfnamefont {T.}~\bibnamefont {Bi\c{c}er}}, \bibinfo {author} {\bibfnamefont {A.}~\bibnamefont {Lanzirotti}}, \bibinfo {author} {\bibfnamefont {M.~G.}\ \bibnamefont {Newville}}, \ and\ \bibinfo {author} {\bibfnamefont {F.~D.}\ \bibnamefont {Carlo}},\ }\bibfield  {title} {\enquote {\bibinfo {title} {Hyperspectral image reconstruction for x-ray fluorescence tomography},}\ }\href {\doibase 10.1364/OE.23.009014} {\bibfield  {journal} {\bibinfo  {journal} {Opt. Express}\ }\textbf {\bibinfo {volume} {23}},\ \bibinfo {pages} {9014--9023} (\bibinfo {year} {2015})}\BibitemShut {NoStop}%
\bibitem [{\citenamefont {Chen}\ \emph {et~al.}(2021)\citenamefont {Chen}, \citenamefont {Lastra}, \citenamefont {Paunesku}, \citenamefont {Antipova}, \citenamefont {Li}, \citenamefont {Deng}, \citenamefont {Luo}, \citenamefont {Wanzer}, \citenamefont {Popovic}, \citenamefont {Li}, \citenamefont {Glasco}, \citenamefont {Jacobsen}, \citenamefont {Vogt},\ and\ \citenamefont {Woloschak}}]{Chen_2021}%
  \BibitemOpen
  \bibfield  {author} {\bibinfo {author} {\bibfnamefont {S.}~\bibnamefont {Chen}}, \bibinfo {author} {\bibfnamefont {R.~O.}\ \bibnamefont {Lastra}}, \bibinfo {author} {\bibfnamefont {T.}~\bibnamefont {Paunesku}}, \bibinfo {author} {\bibfnamefont {O.}~\bibnamefont {Antipova}}, \bibinfo {author} {\bibfnamefont {L.}~\bibnamefont {Li}}, \bibinfo {author} {\bibfnamefont {J.}~\bibnamefont {Deng}}, \bibinfo {author} {\bibfnamefont {Y.}~\bibnamefont {Luo}}, \bibinfo {author} {\bibfnamefont {M.~B.}\ \bibnamefont {Wanzer}}, \bibinfo {author} {\bibfnamefont {J.}~\bibnamefont {Popovic}}, \bibinfo {author} {\bibfnamefont {Y.}~\bibnamefont {Li}}, \bibinfo {author} {\bibfnamefont {A.~D.}\ \bibnamefont {Glasco}}, \bibinfo {author} {\bibfnamefont {C.}~\bibnamefont {Jacobsen}}, \bibinfo {author} {\bibfnamefont {S.}~\bibnamefont {Vogt}}, \ and\ \bibinfo {author} {\bibfnamefont {G.~E.}\ \bibnamefont {Woloschak}},\ }\bibfield  {title} {\enquote {\bibinfo {title} {Development of multi-scale x-ray fluorescence tomography for
  examination of nanocomposite-treated biological samples},}\ }\href {\doibase 10.3390/cancers13174497} {\bibfield  {journal} {\bibinfo  {journal} {Cancers}\ }\textbf {\bibinfo {volume} {13}} (\bibinfo {year} {2021}),\ 10.3390/cancers13174497}\BibitemShut {NoStop}%
\bibitem [{\citenamefont {Bergamaschi}\ \emph {et~al.}(2016)\citenamefont {Bergamaschi}, \citenamefont {Medjoubi}, \citenamefont {Messaoudi}, \citenamefont {Marco},\ and\ \citenamefont {Somogyi}}]{Bergamaschi_2016}%
  \BibitemOpen
  \bibfield  {author} {\bibinfo {author} {\bibfnamefont {A.}~\bibnamefont {Bergamaschi}}, \bibinfo {author} {\bibfnamefont {K.}~\bibnamefont {Medjoubi}}, \bibinfo {author} {\bibfnamefont {C.}~\bibnamefont {Messaoudi}}, \bibinfo {author} {\bibfnamefont {S.}~\bibnamefont {Marco}}, \ and\ \bibinfo {author} {\bibfnamefont {A.}~\bibnamefont {Somogyi}},\ }\bibfield  {title} {\enquote {\bibinfo {title} {{{\it MMX-I}: data-processing software for multimodal X-ray imaging and tomography}},}\ }\href {\doibase 10.1107/S1600577516003052} {\bibfield  {journal} {\bibinfo  {journal} {Journal of Synchrotron Radiation}\ }\textbf {\bibinfo {volume} {23}},\ \bibinfo {pages} {783--794} (\bibinfo {year} {2016})}\BibitemShut {NoStop}%
\bibitem [{\citenamefont {Spiers}\ \emph {et~al.}(2022)\citenamefont {Spiers}, \citenamefont {Brueckner}, \citenamefont {Garrevoet}, \citenamefont {Falkenberg},\ and\ \citenamefont {van~der Ent}}]{Spiers_2022}%
  \BibitemOpen
  \bibfield  {author} {\bibinfo {author} {\bibfnamefont {K.~M.}\ \bibnamefont {Spiers}}, \bibinfo {author} {\bibfnamefont {D.}~\bibnamefont {Brueckner}}, \bibinfo {author} {\bibfnamefont {J.}~\bibnamefont {Garrevoet}}, \bibinfo {author} {\bibfnamefont {G.}~\bibnamefont {Falkenberg}}, \ and\ \bibinfo {author} {\bibfnamefont {A.}~\bibnamefont {van~der Ent}},\ }\bibfield  {title} {\enquote {\bibinfo {title} {Synchrotron xfm tomography for elucidating metals and metalloids in hyperaccumulator plants},}\ }\href {\doibase 10.1093/mtomcs/mfac069} {\bibfield  {journal} {\bibinfo  {journal} {Metallomics}\ }\textbf {\bibinfo {volume} {14}},\ \bibinfo {pages} {mfac069} (\bibinfo {year} {2022})},\ \Eprint {http://arxiv.org/abs/https://academic.oup.com/metallomics/article-pdf/14/11/mfac069/56557214/mfac069.pdf} {https://academic.oup.com/metallomics/article-pdf/14/11/mfac069/56557214/mfac069.pdf} \BibitemShut {NoStop}%
\bibitem [{\citenamefont {Lanzirotti}\ \emph {et~al.}(2024)\citenamefont {Lanzirotti}, \citenamefont {Sutton}, \citenamefont {Newville}, \citenamefont {Brearley},\ and\ \citenamefont {Tschauner}}]{Lanzirotti_2024}%
  \BibitemOpen
  \bibfield  {author} {\bibinfo {author} {\bibfnamefont {A.}~\bibnamefont {Lanzirotti}}, \bibinfo {author} {\bibfnamefont {S.~R.}\ \bibnamefont {Sutton}}, \bibinfo {author} {\bibfnamefont {M.}~\bibnamefont {Newville}}, \bibinfo {author} {\bibfnamefont {A.}~\bibnamefont {Brearley}}, \ and\ \bibinfo {author} {\bibfnamefont {O.}~\bibnamefont {Tschauner}},\ }\bibfield  {title} {\enquote {\bibinfo {title} {Focused‐beam x‐ray fluorescence and diffraction microtomographies for mineralogical and chemical characterization of unsectioned extraterrestrial samples},}\ }\href {\doibase 10.1111/maps.14130} {\bibfield  {journal} {\bibinfo  {journal} {Meteoritics and Planetary Science}\ }\textbf {\bibinfo {volume} {59}} (\bibinfo {year} {2024}),\ 10.1111/maps.14130}\BibitemShut {NoStop}%
\bibitem [{\citenamefont {Hogan}, \citenamefont {Gonsalves},\ and\ \citenamefont {Krieger}(1991)}]{Hogan_1991}%
  \BibitemOpen
  \bibfield  {author} {\bibinfo {author} {\bibfnamefont {J.}~\bibnamefont {Hogan}}, \bibinfo {author} {\bibfnamefont {R.}~\bibnamefont {Gonsalves}}, \ and\ \bibinfo {author} {\bibfnamefont {A.}~\bibnamefont {Krieger}},\ }\bibfield  {title} {\enquote {\bibinfo {title} {Fluorescent computer tomography: a model for correction of x-ray absorption},}\ }\href {\doibase 10.1109/23.124168} {\bibfield  {journal} {\bibinfo  {journal} {IEEE Transactions on Nuclear Science}\ }\textbf {\bibinfo {volume} {38}},\ \bibinfo {pages} {1721--1727} (\bibinfo {year} {1991})}\BibitemShut {NoStop}%
\bibitem [{\citenamefont {Miqueles}\ and\ \citenamefont {De~Pierro}(2010)}]{Miqueles_2010}%
  \BibitemOpen
  \bibfield  {author} {\bibinfo {author} {\bibfnamefont {E.~X.}\ \bibnamefont {Miqueles}}\ and\ \bibinfo {author} {\bibfnamefont {A.~R.}\ \bibnamefont {De~Pierro}},\ }\bibfield  {title} {\enquote {\bibinfo {title} {Exact analytic reconstruction in x-ray fluorescence ct and approximated versions},}\ }\href {\doibase 10.1088/0031-9155/55/4/007} {\bibfield  {journal} {\bibinfo  {journal} {Physics in Medicine \& Biology}\ }\textbf {\bibinfo {volume} {55}},\ \bibinfo {pages} {1007} (\bibinfo {year} {2010})}\BibitemShut {NoStop}%
\bibitem [{\citenamefont {Golosio}\ \emph {et~al.}(2003)\citenamefont {Golosio}, \citenamefont {Simionovici}, \citenamefont {Somogyi}, \citenamefont {Lemelle}, \citenamefont {Chukalina},\ and\ \citenamefont {Brunetti}}]{Golosio_2003}%
  \BibitemOpen
  \bibfield  {author} {\bibinfo {author} {\bibfnamefont {B.}~\bibnamefont {Golosio}}, \bibinfo {author} {\bibfnamefont {A.}~\bibnamefont {Simionovici}}, \bibinfo {author} {\bibfnamefont {A.}~\bibnamefont {Somogyi}}, \bibinfo {author} {\bibfnamefont {L.}~\bibnamefont {Lemelle}}, \bibinfo {author} {\bibfnamefont {M.}~\bibnamefont {Chukalina}}, \ and\ \bibinfo {author} {\bibfnamefont {A.}~\bibnamefont {Brunetti}},\ }\bibfield  {title} {\enquote {\bibinfo {title} {Internal elemental microanalysis combining x-ray fluorescence, compton and transmission tomography},}\ }\href {\doibase 10.1063/1.1578176} {\bibfield  {journal} {\bibinfo  {journal} {Journal of Applied Physics}\ }\textbf {\bibinfo {volume} {94}},\ \bibinfo {pages} {145--156} (\bibinfo {year} {2003})}\BibitemShut {NoStop}%
\bibitem [{\citenamefont {Vekemans}\ \emph {et~al.}(2004)\citenamefont {Vekemans}, \citenamefont {Vincze}, \citenamefont {Brenker},\ and\ \citenamefont {Adams}}]{Vekemans_2004}%
  \BibitemOpen
  \bibfield  {author} {\bibinfo {author} {\bibfnamefont {B.}~\bibnamefont {Vekemans}}, \bibinfo {author} {\bibfnamefont {L.}~\bibnamefont {Vincze}}, \bibinfo {author} {\bibfnamefont {F.~E.}\ \bibnamefont {Brenker}}, \ and\ \bibinfo {author} {\bibfnamefont {F.}~\bibnamefont {Adams}},\ }\bibfield  {title} {\enquote {\bibinfo {title} {Processing of three-dimensional microscopic x-ray fluorescence data},}\ }\href {\doibase 10.1039/B404300F} {\bibfield  {journal} {\bibinfo  {journal} {J. Anal. At. Spectrom.}\ }\textbf {\bibinfo {volume} {19}},\ \bibinfo {pages} {1302--1308} (\bibinfo {year} {2004})}\BibitemShut {NoStop}%
\bibitem [{\citenamefont {La~Riviere}\ and\ \citenamefont {Vargas}(2006)}]{Riviere_2006}%
  \BibitemOpen
  \bibfield  {author} {\bibinfo {author} {\bibfnamefont {P.}~\bibnamefont {La~Riviere}}\ and\ \bibinfo {author} {\bibfnamefont {P.}~\bibnamefont {Vargas}},\ }\bibfield  {title} {\enquote {\bibinfo {title} {Monotonic penalized-likelihood image reconstruction for x-ray fluorescence computed tomography},}\ }\href {\doibase 10.1109/TMI.2006.877441} {\bibfield  {journal} {\bibinfo  {journal} {IEEE Transactions on Medical Imaging}\ }\textbf {\bibinfo {volume} {25}},\ \bibinfo {pages} {1117--1129} (\bibinfo {year} {2006})}\BibitemShut {NoStop}%
\bibitem [{\citenamefont {Miqueles}\ and\ \citenamefont {De~Pierro}(2011)}]{Miqueles_2011}%
  \BibitemOpen
  \bibfield  {author} {\bibinfo {author} {\bibfnamefont {E.~X.}\ \bibnamefont {Miqueles}}\ and\ \bibinfo {author} {\bibfnamefont {A.~R.}\ \bibnamefont {De~Pierro}},\ }\bibfield  {title} {\enquote {\bibinfo {title} {Iterative reconstruction in x-ray fluorescence tomography based on radon inversion},}\ }\href {\doibase 10.1109/TMI.2010.2085011} {\bibfield  {journal} {\bibinfo  {journal} {IEEE Transactions on Medical Imaging}\ }\textbf {\bibinfo {volume} {30}},\ \bibinfo {pages} {438--450} (\bibinfo {year} {2011})}\BibitemShut {NoStop}%
\bibitem [{\citenamefont {Yang}\ \emph {et~al.}(2012)\citenamefont {Yang}, \citenamefont {Deng}, \citenamefont {Lv}, \citenamefont {Shen}, \citenamefont {Chen}, \citenamefont {Wang}, \citenamefont {Du}, \citenamefont {Yan}, \citenamefont {Xiao},\ and\ \citenamefont {Xu}}]{Yang_2012}%
  \BibitemOpen
  \bibfield  {author} {\bibinfo {author} {\bibfnamefont {Q.}~\bibnamefont {Yang}}, \bibinfo {author} {\bibfnamefont {B.}~\bibnamefont {Deng}}, \bibinfo {author} {\bibfnamefont {W.}~\bibnamefont {Lv}}, \bibinfo {author} {\bibfnamefont {F.}~\bibnamefont {Shen}}, \bibinfo {author} {\bibfnamefont {R.}~\bibnamefont {Chen}}, \bibinfo {author} {\bibfnamefont {Y.}~\bibnamefont {Wang}}, \bibinfo {author} {\bibfnamefont {G.}~\bibnamefont {Du}}, \bibinfo {author} {\bibfnamefont {F.}~\bibnamefont {Yan}}, \bibinfo {author} {\bibfnamefont {T.}~\bibnamefont {Xiao}}, \ and\ \bibinfo {author} {\bibfnamefont {H.}~\bibnamefont {Xu}},\ }\bibfield  {title} {\enquote {\bibinfo {title} {{Fast and accurate X-ray fluorescence computed tomography imaging with the ordered-subsets expectation maximization algorithm}},}\ }\href {\doibase 10.1107/S0909049511052253} {\bibfield  {journal} {\bibinfo  {journal} {Journal of Synchrotron Radiation}\ }\textbf {\bibinfo {volume} {19}},\ \bibinfo {pages} {210--215} (\bibinfo {year}
  {2012})}\BibitemShut {NoStop}%
\bibitem [{\citenamefont {Liu}\ \emph {et~al.}(2015)\citenamefont {Liu}, \citenamefont {Huang}, \citenamefont {Xu}, \citenamefont {Yan}, \citenamefont {Li}, \citenamefont {Feng},\ and\ \citenamefont {Feng}}]{Liu_2015}%
  \BibitemOpen
  \bibfield  {author} {\bibinfo {author} {\bibfnamefont {L.}~\bibnamefont {Liu}}, \bibinfo {author} {\bibfnamefont {Y.}~\bibnamefont {Huang}}, \bibinfo {author} {\bibfnamefont {Q.}~\bibnamefont {Xu}}, \bibinfo {author} {\bibfnamefont {L.-T.}\ \bibnamefont {Yan}}, \bibinfo {author} {\bibfnamefont {L.}~\bibnamefont {Li}}, \bibinfo {author} {\bibfnamefont {S.-L.}\ \bibnamefont {Feng}}, \ and\ \bibinfo {author} {\bibfnamefont {X.-Q.}\ \bibnamefont {Feng}},\ }\bibfield  {title} {\enquote {\bibinfo {title} {Attenuation correction of l-shell x-ray fluorescence computed tomography imaging*},}\ }\href {\doibase 10.1088/1674-1137/39/3/038203} {\bibfield  {journal} {\bibinfo  {journal} {Chinese Physics C}\ }\textbf {\bibinfo {volume} {39}},\ \bibinfo {pages} {038203} (\bibinfo {year} {2015})}\BibitemShut {NoStop}%
\bibitem [{\citenamefont {Gr{\"a}fenstein}\ \emph {et~al.}(2023)\citenamefont {Gr{\"a}fenstein}, \citenamefont {Br{\"u}ckner}, \citenamefont {Rumancev}, \citenamefont {Garrevoet}, \citenamefont {Galbierz}, \citenamefont {Schroeder}, \citenamefont {Schroer}, \citenamefont {Falkenberg},\ and\ \citenamefont {Rosenhahn}}]{Grafenstein_2023}%
  \BibitemOpen
  \bibfield  {author} {\bibinfo {author} {\bibfnamefont {A.}~\bibnamefont {Gr{\"a}fenstein}}, \bibinfo {author} {\bibfnamefont {D.}~\bibnamefont {Br{\"u}ckner}}, \bibinfo {author} {\bibfnamefont {C.}~\bibnamefont {Rumancev}}, \bibinfo {author} {\bibfnamefont {J.}~\bibnamefont {Garrevoet}}, \bibinfo {author} {\bibfnamefont {V.}~\bibnamefont {Galbierz}}, \bibinfo {author} {\bibfnamefont {W.~H.}\ \bibnamefont {Schroeder}}, \bibinfo {author} {\bibfnamefont {C.~G.}\ \bibnamefont {Schroer}}, \bibinfo {author} {\bibfnamefont {G.}~\bibnamefont {Falkenberg}}, \ and\ \bibinfo {author} {\bibfnamefont {A.}~\bibnamefont {Rosenhahn}},\ }\bibfield  {title} {\enquote {\bibinfo {title} {Single-slice xrf mapping of light elements in frozen-hydrated allium schoenoprasum via a self-absorption-corrected hyperspectral tomographic reconstruction approach},}\ }\href {\doibase 10.1021/acs.analchem.3c00188} {\bibfield  {journal} {\bibinfo  {journal} {Analytical Chemistry}\ }\textbf {\bibinfo {volume} {95}},\ \bibinfo {pages}
  {10186--10195} (\bibinfo {year} {2023})}\BibitemShut {NoStop}%
\bibitem [{\citenamefont {Huang}, \citenamefont {Limburg},\ and\ \citenamefont {Rohtla}(2017)}]{Huang_2017}%
  \BibitemOpen
  \bibfield  {author} {\bibinfo {author} {\bibfnamefont {R.}~\bibnamefont {Huang}}, \bibinfo {author} {\bibfnamefont {K.}~\bibnamefont {Limburg}}, \ and\ \bibinfo {author} {\bibfnamefont {M.}~\bibnamefont {Rohtla}},\ }\bibfield  {title} {\enquote {\bibinfo {title} {Quantitative x-ray fluorescence computed tomography for low-z samples using an iterative absorption correction algorithm},}\ }\href {\doibase 10.1063/1.4983804} {\bibfield  {journal} {\bibinfo  {journal} {AIP Advances}\ }\textbf {\bibinfo {volume} {7}},\ \bibinfo {pages} {055111} (\bibinfo {year} {2017})}\BibitemShut {NoStop}%
\bibitem [{\citenamefont {Lohff}\ \emph {et~al.}(2025)\citenamefont {Lohff}, \citenamefont {Haroske}, \citenamefont {Staufer}, \citenamefont {Scheunemann}, \citenamefont {Ziegler}, \citenamefont {Haak}, \citenamefont {Kabayama}, \citenamefont {Huang}, \citenamefont {Fukase},\ and\ \citenamefont {Gr{"u}ner}}]{Lohff_2025}%
  \BibitemOpen
  \bibfield  {author} {\bibinfo {author} {\bibfnamefont {M.}~\bibnamefont {Lohff}}, \bibinfo {author} {\bibfnamefont {G.}~\bibnamefont {Haroske}}, \bibinfo {author} {\bibfnamefont {T.}~\bibnamefont {Staufer}}, \bibinfo {author} {\bibfnamefont {J.}~\bibnamefont {Scheunemann}}, \bibinfo {author} {\bibfnamefont {F.}~\bibnamefont {Ziegler}}, \bibinfo {author} {\bibfnamefont {J.}~\bibnamefont {Haak}}, \bibinfo {author} {\bibfnamefont {K.}~\bibnamefont {Kabayama}}, \bibinfo {author} {\bibfnamefont {X.}~\bibnamefont {Huang}}, \bibinfo {author} {\bibfnamefont {K.}~\bibnamefont {Fukase}}, \ and\ \bibinfo {author} {\bibfnamefont {F.}~\bibnamefont {Gr{"u}ner}},\ }\bibfield  {title} {\enquote {\bibinfo {title} {Ct-based attenuation correction algorithm for quantitative l-shell x-ray fluorescence imaging of gold nanoparticles in murine tumor tissues},}\ }\href {\doibase 10.3390/diseases13120403} {\bibfield  {journal} {\bibinfo  {journal} {Diseases}\ }\textbf {\bibinfo {volume} {13}} (\bibinfo {year} {2025}),\
  10.3390/diseases13120403}\BibitemShut {NoStop}%
\bibitem [{\citenamefont {Shaker}, \citenamefont {Larsson},\ and\ \citenamefont {Hertz}(2019)}]{Shaker_2019}%
  \BibitemOpen
  \bibfield  {author} {\bibinfo {author} {\bibfnamefont {K.}~\bibnamefont {Shaker}}, \bibinfo {author} {\bibfnamefont {J.~C.}\ \bibnamefont {Larsson}}, \ and\ \bibinfo {author} {\bibfnamefont {H.~M.}\ \bibnamefont {Hertz}},\ }\bibfield  {title} {\enquote {\bibinfo {title} {Quantitative predictions in small-animal x-ray fluorescence tomography},}\ }\href {\doibase 10.1364/BOE.10.003773} {\bibfield  {journal} {\bibinfo  {journal} {Biomed. Opt. Express}\ }\textbf {\bibinfo {volume} {10}},\ \bibinfo {pages} {3773--3788} (\bibinfo {year} {2019})}\BibitemShut {NoStop}%
\bibitem [{\citenamefont {Gao}\ \emph {et~al.}(2021)\citenamefont {Gao}, \citenamefont {Aelterman}, \citenamefont {Laforce}, \citenamefont {Van~Hoorebeke}, \citenamefont {Vincze},\ and\ \citenamefont {Boone}}]{Gao_2021}%
  \BibitemOpen
  \bibfield  {author} {\bibinfo {author} {\bibfnamefont {B.}~\bibnamefont {Gao}}, \bibinfo {author} {\bibfnamefont {J.}~\bibnamefont {Aelterman}}, \bibinfo {author} {\bibfnamefont {B.}~\bibnamefont {Laforce}}, \bibinfo {author} {\bibfnamefont {L.}~\bibnamefont {Van~Hoorebeke}}, \bibinfo {author} {\bibfnamefont {L.}~\bibnamefont {Vincze}}, \ and\ \bibinfo {author} {\bibfnamefont {M.}~\bibnamefont {Boone}},\ }\bibfield  {title} {\enquote {\bibinfo {title} {Self-absorption correction in x-ray fluorescence- computed tomography with deep convolutional neural network},}\ }\href {\doibase 10.1109/TNS.2021.3079629} {\bibfield  {journal} {\bibinfo  {journal} {IEEE Transactions on Nuclear Science}\ }\textbf {\bibinfo {volume} {68}},\ \bibinfo {pages} {1194--1206} (\bibinfo {year} {2021})}\BibitemShut {NoStop}%
\bibitem [{\citenamefont {Mengying}\ \emph {et~al.}(2023)\citenamefont {Mengying}, \citenamefont {Shanghai}, \citenamefont {Xinyu}, \citenamefont {Binbin}, \citenamefont {Shenghui},\ and\ \citenamefont {Xue}}]{Mengying_2023}%
  \BibitemOpen
  \bibfield  {author} {\bibinfo {author} {\bibfnamefont {S.}~\bibnamefont {Mengying}}, \bibinfo {author} {\bibfnamefont {J.}~\bibnamefont {Shanghai}}, \bibinfo {author} {\bibfnamefont {H.}~\bibnamefont {Xinyu}}, \bibinfo {author} {\bibfnamefont {L.}~\bibnamefont {Binbin}}, \bibinfo {author} {\bibfnamefont {S.}~\bibnamefont {Shenghui}}, \ and\ \bibinfo {author} {\bibfnamefont {Z.}~\bibnamefont {Xue}},\ }\bibfield  {title} {\enquote {\bibinfo {title} {Deep learning-based self-absorption correction method for fan-beam x-ray fluorescence ct},}\ }in\ \href {\doibase 10.1109/ICOCN59242.2023.10236281} {\emph {\bibinfo {booktitle} {2023 21st International Conference on Optical Communications and Networks (ICOCN)}}}\ (\bibinfo {year} {2023})\ pp.\ \bibinfo {pages} {1--3}\BibitemShut {NoStop}%
\bibitem [{\citenamefont {Kaphle}, \citenamefont {Jayarathna},\ and\ \citenamefont {Cho}(2025)}]{Kaphle_2025}%
  \BibitemOpen
  \bibfield  {author} {\bibinfo {author} {\bibfnamefont {A.}~\bibnamefont {Kaphle}}, \bibinfo {author} {\bibfnamefont {S.}~\bibnamefont {Jayarathna}}, \ and\ \bibinfo {author} {\bibfnamefont {S.~H.}\ \bibnamefont {Cho}},\ }\bibfield  {title} {\enquote {\bibinfo {title} {Deep learning based rapid x-ray fluorescence signal extraction and image reconstruction for preclinical benchtop x-ray fluorescence computed tomography applications},}\ }\href {\doibase 10.1038/s41598-025-03900-0} {\bibfield  {journal} {\bibinfo  {journal} {Scientific Reports}\ }\textbf {\bibinfo {volume} {15}},\ \bibinfo {pages} {19588} (\bibinfo {year} {2025})}\BibitemShut {NoStop}%
\bibitem [{\citenamefont {Wang}\ \emph {et~al.}(2023)\citenamefont {Wang}, \citenamefont {Fu}, \citenamefont {Du}, \citenamefont {Gao}, \citenamefont {Huang}, \citenamefont {Liu}, \citenamefont {Chandak}, \citenamefont {Liu}, \citenamefont {Van~Katwyk}, \citenamefont {Deac}, \citenamefont {Anandkumar}, \citenamefont {Bergen}, \citenamefont {Gomes}, \citenamefont {Ho}, \citenamefont {Kohli}, \citenamefont {Lasenby}, \citenamefont {Leskovec}, \citenamefont {Liu}, \citenamefont {Manrai}, \citenamefont {Marks}, \citenamefont {Ramsundar}, \citenamefont {Song}, \citenamefont {Sun}, \citenamefont {Tang}, \citenamefont {Veli{\v{c}}kovi{\'{c}}}, \citenamefont {Welling}, \citenamefont {Zhang}, \citenamefont {Coley}, \citenamefont {Bengio},\ and\ \citenamefont {Zitnik}}]{Wang_2023}%
  \BibitemOpen
  \bibfield  {author} {\bibinfo {author} {\bibfnamefont {H.}~\bibnamefont {Wang}}, \bibinfo {author} {\bibfnamefont {T.}~\bibnamefont {Fu}}, \bibinfo {author} {\bibfnamefont {Y.}~\bibnamefont {Du}}, \bibinfo {author} {\bibfnamefont {W.}~\bibnamefont {Gao}}, \bibinfo {author} {\bibfnamefont {K.}~\bibnamefont {Huang}}, \bibinfo {author} {\bibfnamefont {Z.}~\bibnamefont {Liu}}, \bibinfo {author} {\bibfnamefont {P.}~\bibnamefont {Chandak}}, \bibinfo {author} {\bibfnamefont {S.}~\bibnamefont {Liu}}, \bibinfo {author} {\bibfnamefont {P.}~\bibnamefont {Van~Katwyk}}, \bibinfo {author} {\bibfnamefont {A.}~\bibnamefont {Deac}}, \bibinfo {author} {\bibfnamefont {A.}~\bibnamefont {Anandkumar}}, \bibinfo {author} {\bibfnamefont {K.}~\bibnamefont {Bergen}}, \bibinfo {author} {\bibfnamefont {C.~P.}\ \bibnamefont {Gomes}}, \bibinfo {author} {\bibfnamefont {S.}~\bibnamefont {Ho}}, \bibinfo {author} {\bibfnamefont {P.}~\bibnamefont {Kohli}}, \bibinfo {author} {\bibfnamefont {J.}~\bibnamefont {Lasenby}}, \bibinfo {author}
  {\bibfnamefont {J.}~\bibnamefont {Leskovec}}, \bibinfo {author} {\bibfnamefont {T.-Y.}\ \bibnamefont {Liu}}, \bibinfo {author} {\bibfnamefont {A.}~\bibnamefont {Manrai}}, \bibinfo {author} {\bibfnamefont {D.}~\bibnamefont {Marks}}, \bibinfo {author} {\bibfnamefont {B.}~\bibnamefont {Ramsundar}}, \bibinfo {author} {\bibfnamefont {L.}~\bibnamefont {Song}}, \bibinfo {author} {\bibfnamefont {J.}~\bibnamefont {Sun}}, \bibinfo {author} {\bibfnamefont {J.}~\bibnamefont {Tang}}, \bibinfo {author} {\bibfnamefont {P.}~\bibnamefont {Veli{\v{c}}kovi{\'{c}}}}, \bibinfo {author} {\bibfnamefont {M.}~\bibnamefont {Welling}}, \bibinfo {author} {\bibfnamefont {L.}~\bibnamefont {Zhang}}, \bibinfo {author} {\bibfnamefont {C.~W.}\ \bibnamefont {Coley}}, \bibinfo {author} {\bibfnamefont {Y.}~\bibnamefont {Bengio}}, \ and\ \bibinfo {author} {\bibfnamefont {M.}~\bibnamefont {Zitnik}},\ }\bibfield  {title} {\enquote {\bibinfo {title} {Scientific discovery in the age of artificial intelligence},}\ }\href {\doibase
  10.1038/s41586-023-06221-2} {\bibfield  {journal} {\bibinfo  {journal} {Nature}\ }\textbf {\bibinfo {volume} {620}},\ \bibinfo {pages} {47--60} (\bibinfo {year} {2023})}\BibitemShut {NoStop}%
\bibitem [{\citenamefont {Reichstein}\ \emph {et~al.}(2019)\citenamefont {Reichstein}, \citenamefont {Camps-Valls}, \citenamefont {Stevens}, \citenamefont {Jung}, \citenamefont {Denzler}, \citenamefont {Carvalhais},\ and\ \citenamefont {{Prabhat}}}]{Reichstein_2019}%
  \BibitemOpen
  \bibfield  {author} {\bibinfo {author} {\bibfnamefont {M.}~\bibnamefont {Reichstein}}, \bibinfo {author} {\bibfnamefont {G.}~\bibnamefont {Camps-Valls}}, \bibinfo {author} {\bibfnamefont {B.}~\bibnamefont {Stevens}}, \bibinfo {author} {\bibfnamefont {M.}~\bibnamefont {Jung}}, \bibinfo {author} {\bibfnamefont {J.}~\bibnamefont {Denzler}}, \bibinfo {author} {\bibfnamefont {N.}~\bibnamefont {Carvalhais}}, \ and\ \bibinfo {author} {\bibnamefont {{Prabhat}}},\ }\bibfield  {title} {\enquote {\bibinfo {title} {Deep learning and process understanding for data-driven earth system science},}\ }\href {\doibase 10.1038/s41586-019-0912-1} {\bibfield  {journal} {\bibinfo  {journal} {Nature}\ }\textbf {\bibinfo {volume} {566}},\ \bibinfo {pages} {195--204} (\bibinfo {year} {2019})}\BibitemShut {NoStop}%
\bibitem [{\citenamefont {Krenn}\ \emph {et~al.}(2022)\citenamefont {Krenn}, \citenamefont {Pollice}, \citenamefont {Guo}, \citenamefont {Aldeghi}, \citenamefont {Cervera-Lierta}, \citenamefont {Friederich}, \citenamefont {dos Passos Gomes}, \citenamefont {H{\"a}se}, \citenamefont {Jinich}, \citenamefont {Nigam}, \citenamefont {Yao},\ and\ \citenamefont {Aspuru-Guzik}}]{Krenn_2022}%
  \BibitemOpen
  \bibfield  {author} {\bibinfo {author} {\bibfnamefont {M.}~\bibnamefont {Krenn}}, \bibinfo {author} {\bibfnamefont {R.}~\bibnamefont {Pollice}}, \bibinfo {author} {\bibfnamefont {S.~Y.}\ \bibnamefont {Guo}}, \bibinfo {author} {\bibfnamefont {M.}~\bibnamefont {Aldeghi}}, \bibinfo {author} {\bibfnamefont {A.}~\bibnamefont {Cervera-Lierta}}, \bibinfo {author} {\bibfnamefont {P.}~\bibnamefont {Friederich}}, \bibinfo {author} {\bibfnamefont {G.}~\bibnamefont {dos Passos Gomes}}, \bibinfo {author} {\bibfnamefont {F.}~\bibnamefont {H{\"a}se}}, \bibinfo {author} {\bibfnamefont {A.}~\bibnamefont {Jinich}}, \bibinfo {author} {\bibfnamefont {A.}~\bibnamefont {Nigam}}, \bibinfo {author} {\bibfnamefont {Z.}~\bibnamefont {Yao}}, \ and\ \bibinfo {author} {\bibfnamefont {A.}~\bibnamefont {Aspuru-Guzik}},\ }\bibfield  {title} {\enquote {\bibinfo {title} {On scientific understanding with artificial intelligence},}\ }\href {\doibase 10.1038/s42254-022-00518-3} {\bibfield  {journal} {\bibinfo  {journal} {Nature Reviews
  Physics}\ }\textbf {\bibinfo {volume} {4}},\ \bibinfo {pages} {761--769} (\bibinfo {year} {2022})}\BibitemShut {NoStop}%
\bibitem [{\citenamefont {Karniadakis}\ \emph {et~al.}(2021)\citenamefont {Karniadakis}, \citenamefont {Kevrekidis}, \citenamefont {Lu}, \citenamefont {Perdikaris}, \citenamefont {Wang},\ and\ \citenamefont {Yang}}]{Karniadakis_2021}%
  \BibitemOpen
  \bibfield  {author} {\bibinfo {author} {\bibfnamefont {G.~E.}\ \bibnamefont {Karniadakis}}, \bibinfo {author} {\bibfnamefont {I.~G.}\ \bibnamefont {Kevrekidis}}, \bibinfo {author} {\bibfnamefont {L.}~\bibnamefont {Lu}}, \bibinfo {author} {\bibfnamefont {P.}~\bibnamefont {Perdikaris}}, \bibinfo {author} {\bibfnamefont {S.}~\bibnamefont {Wang}}, \ and\ \bibinfo {author} {\bibfnamefont {L.}~\bibnamefont {Yang}},\ }\bibfield  {title} {\enquote {\bibinfo {title} {Physics-informed machine learning},}\ }\href {\doibase 10.1038/s42254-021-00314-5} {\bibfield  {journal} {\bibinfo  {journal} {Nature Reviews Physics}\ }\textbf {\bibinfo {volume} {3}},\ \bibinfo {pages} {422--440} (\bibinfo {year} {2021})}\BibitemShut {NoStop}%
\bibitem [{\citenamefont {Thiyagalingam}\ \emph {et~al.}(2022)\citenamefont {Thiyagalingam}, \citenamefont {Shankar}, \citenamefont {Fox},\ and\ \citenamefont {Hey}}]{Thiyagalingam_2022}%
  \BibitemOpen
  \bibfield  {author} {\bibinfo {author} {\bibfnamefont {J.}~\bibnamefont {Thiyagalingam}}, \bibinfo {author} {\bibfnamefont {M.}~\bibnamefont {Shankar}}, \bibinfo {author} {\bibfnamefont {G.}~\bibnamefont {Fox}}, \ and\ \bibinfo {author} {\bibfnamefont {T.}~\bibnamefont {Hey}},\ }\bibfield  {title} {\enquote {\bibinfo {title} {Scientific machine learning benchmarks},}\ }\href {\doibase 10.1038/s42254-022-00441-7} {\bibfield  {journal} {\bibinfo  {journal} {Nature Reviews Physics}\ }\textbf {\bibinfo {volume} {4}},\ \bibinfo {pages} {413--420} (\bibinfo {year} {2022})}\BibitemShut {NoStop}%
\bibitem [{\citenamefont {Azizzadenesheli}\ \emph {et~al.}(2024)\citenamefont {Azizzadenesheli}, \citenamefont {Kovachki}, \citenamefont {Li}, \citenamefont {Liu-Schiaffini}, \citenamefont {Kossaifi},\ and\ \citenamefont {Anandkumar}}]{Azizzadenesheli_2024}%
  \BibitemOpen
  \bibfield  {author} {\bibinfo {author} {\bibfnamefont {K.}~\bibnamefont {Azizzadenesheli}}, \bibinfo {author} {\bibfnamefont {N.}~\bibnamefont {Kovachki}}, \bibinfo {author} {\bibfnamefont {Z.}~\bibnamefont {Li}}, \bibinfo {author} {\bibfnamefont {M.}~\bibnamefont {Liu-Schiaffini}}, \bibinfo {author} {\bibfnamefont {J.}~\bibnamefont {Kossaifi}}, \ and\ \bibinfo {author} {\bibfnamefont {A.}~\bibnamefont {Anandkumar}},\ }\bibfield  {title} {\enquote {\bibinfo {title} {Neural operators for accelerating scientific simulations and design},}\ }\href {\doibase 10.1038/s42254-024-00712-5} {\bibfield  {journal} {\bibinfo  {journal} {Nature Reviews Physics}\ }\textbf {\bibinfo {volume} {6}},\ \bibinfo {pages} {320--328} (\bibinfo {year} {2024})}\BibitemShut {NoStop}%
\bibitem [{\citenamefont {Spielberg}\ \emph {et~al.}(2023)\citenamefont {Spielberg}, \citenamefont {Zhong}, \citenamefont {Rematas}, \citenamefont {Jatavallabhula}, \citenamefont {Oztireli}, \citenamefont {Li},\ and\ \citenamefont {Nowrouzezahrai}}]{Spielberg_2023}%
  \BibitemOpen
  \bibfield  {author} {\bibinfo {author} {\bibfnamefont {A.}~\bibnamefont {Spielberg}}, \bibinfo {author} {\bibfnamefont {F.}~\bibnamefont {Zhong}}, \bibinfo {author} {\bibfnamefont {K.}~\bibnamefont {Rematas}}, \bibinfo {author} {\bibfnamefont {K.~M.}\ \bibnamefont {Jatavallabhula}}, \bibinfo {author} {\bibfnamefont {C.}~\bibnamefont {Oztireli}}, \bibinfo {author} {\bibfnamefont {T.-M.}\ \bibnamefont {Li}}, \ and\ \bibinfo {author} {\bibfnamefont {D.}~\bibnamefont {Nowrouzezahrai}},\ }\bibfield  {title} {\enquote {\bibinfo {title} {Differentiable visual computing for inverse problems and machine learning},}\ }\href {\doibase 10.1038/s42256-023-00743-0} {\bibfield  {journal} {\bibinfo  {journal} {Nature Machine Intelligence}\ }\textbf {\bibinfo {volume} {5}},\ \bibinfo {pages} {1189--1199} (\bibinfo {year} {2023})}\BibitemShut {NoStop}%
\bibitem [{\citenamefont {Deistler}\ \emph {et~al.}(2025)\citenamefont {Deistler}, \citenamefont {Kadhim}, \citenamefont {Pals}, \citenamefont {Beck}, \citenamefont {Huang}, \citenamefont {Gloeckler}, \citenamefont {Lappalainen}, \citenamefont {Schr{\"o}der}, \citenamefont {Berens}, \citenamefont {Gon{\c{c}}alves},\ and\ \citenamefont {Macke}}]{Deistler_2025}%
  \BibitemOpen
  \bibfield  {author} {\bibinfo {author} {\bibfnamefont {M.}~\bibnamefont {Deistler}}, \bibinfo {author} {\bibfnamefont {K.~L.}\ \bibnamefont {Kadhim}}, \bibinfo {author} {\bibfnamefont {M.}~\bibnamefont {Pals}}, \bibinfo {author} {\bibfnamefont {J.}~\bibnamefont {Beck}}, \bibinfo {author} {\bibfnamefont {Z.}~\bibnamefont {Huang}}, \bibinfo {author} {\bibfnamefont {M.}~\bibnamefont {Gloeckler}}, \bibinfo {author} {\bibfnamefont {J.~K.}\ \bibnamefont {Lappalainen}}, \bibinfo {author} {\bibfnamefont {C.}~\bibnamefont {Schr{\"o}der}}, \bibinfo {author} {\bibfnamefont {P.}~\bibnamefont {Berens}}, \bibinfo {author} {\bibfnamefont {P.~J.}\ \bibnamefont {Gon{\c{c}}alves}}, \ and\ \bibinfo {author} {\bibfnamefont {J.~H.}\ \bibnamefont {Macke}},\ }\bibfield  {title} {\enquote {\bibinfo {title} {Jaxley: differentiable simulation enables large-scale training of detailed biophysical models of neural dynamics},}\ }\href {\doibase 10.1038/s41592-025-02895-w} {\bibfield  {journal} {\bibinfo  {journal} {Nature Methods}\
  }\textbf {\bibinfo {volume} {22}},\ \bibinfo {pages} {2649--2657} (\bibinfo {year} {2025})}\BibitemShut {NoStop}%
\bibitem [{\citenamefont {Yang}\ \emph {et~al.}(2020)\citenamefont {Yang}, \citenamefont {Kahnt}, \citenamefont {Brückner}, \citenamefont {Schropp}, \citenamefont {Fam}, \citenamefont {Becher}, \citenamefont {Grunwaldt}, \citenamefont {Sheppard},\ and\ \citenamefont {Schroer}}]{xyang}%
  \BibitemOpen
  \bibfield  {author} {\bibinfo {author} {\bibfnamefont {X.}~\bibnamefont {Yang}}, \bibinfo {author} {\bibfnamefont {M.}~\bibnamefont {Kahnt}}, \bibinfo {author} {\bibfnamefont {D.}~\bibnamefont {Brückner}}, \bibinfo {author} {\bibfnamefont {A.}~\bibnamefont {Schropp}}, \bibinfo {author} {\bibfnamefont {Y.}~\bibnamefont {Fam}}, \bibinfo {author} {\bibfnamefont {J.}~\bibnamefont {Becher}}, \bibinfo {author} {\bibfnamefont {J.-D.}\ \bibnamefont {Grunwaldt}}, \bibinfo {author} {\bibfnamefont {T.~L.}\ \bibnamefont {Sheppard}}, \ and\ \bibinfo {author} {\bibfnamefont {C.~G.}\ \bibnamefont {Schroer}},\ }\bibfield  {title} {\enquote {\bibinfo {title} {Tomographic reconstruction with a generative adversarial network},}\ }\href {\doibase https://doi.org/10.1107/S1600577520000831} {\bibfield  {journal} {\bibinfo  {journal} {Journal of Synchrotron Radiation}\ }\textbf {\bibinfo {volume} {27}},\ \bibinfo {pages} {486--493} (\bibinfo {year} {2020})},\ \Eprint
  {http://arxiv.org/abs/https://onlinelibrary.wiley.com/doi/pdf/10.1107/S1600577520000831} {https://onlinelibrary.wiley.com/doi/pdf/10.1107/S1600577520000831} \BibitemShut {NoStop}%
\bibitem [{\citenamefont {De~Carlo}\ \emph {et~al.}(2018)\citenamefont {De~Carlo}, \citenamefont {Gürsoy}, \citenamefont {Ching}, \citenamefont {Batenburg}, \citenamefont {Ludwig}, \citenamefont {Mancini}, \citenamefont {Marone}, \citenamefont {Mokso}, \citenamefont {Pelt}, \citenamefont {Sijbers},\ and\ \citenamefont {Rivers}}]{TomoBank}%
  \BibitemOpen
  \bibfield  {author} {\bibinfo {author} {\bibfnamefont {F.}~\bibnamefont {De~Carlo}}, \bibinfo {author} {\bibfnamefont {D.}~\bibnamefont {Gürsoy}}, \bibinfo {author} {\bibfnamefont {D.~J.}\ \bibnamefont {Ching}}, \bibinfo {author} {\bibfnamefont {K.~J.}\ \bibnamefont {Batenburg}}, \bibinfo {author} {\bibfnamefont {W.}~\bibnamefont {Ludwig}}, \bibinfo {author} {\bibfnamefont {L.}~\bibnamefont {Mancini}}, \bibinfo {author} {\bibfnamefont {F.}~\bibnamefont {Marone}}, \bibinfo {author} {\bibfnamefont {R.}~\bibnamefont {Mokso}}, \bibinfo {author} {\bibfnamefont {D.~M.}\ \bibnamefont {Pelt}}, \bibinfo {author} {\bibfnamefont {J.}~\bibnamefont {Sijbers}}, \ and\ \bibinfo {author} {\bibfnamefont {M.}~\bibnamefont {Rivers}},\ }\bibfield  {title} {\enquote {\bibinfo {title} {Tomobank: a tomographic data repository for computational x-ray science},}\ }\href {\doibase 10.1088/1361-6501/aa9c19} {\bibfield  {journal} {\bibinfo  {journal} {Measurement Science and Technology}\ }\textbf {\bibinfo {volume} {29}},\ \bibinfo
  {pages} {034004} (\bibinfo {year} {2018})}\BibitemShut {NoStop}%
\bibitem [{\citenamefont {Kim}\ \emph {et~al.}(2006)\citenamefont {Kim}, \citenamefont {Punshon}, \citenamefont {Lanzirotti}, \citenamefont {Li}, \citenamefont {Alonso}, \citenamefont {Ecker}, \citenamefont {Kaplan},\ and\ \citenamefont {Guerinot}}]{kim_arabidopsis_2006}%
  \BibitemOpen
  \bibfield  {author} {\bibinfo {author} {\bibfnamefont {S.~A.}\ \bibnamefont {Kim}}, \bibinfo {author} {\bibfnamefont {T.}~\bibnamefont {Punshon}}, \bibinfo {author} {\bibfnamefont {A.}~\bibnamefont {Lanzirotti}}, \bibinfo {author} {\bibfnamefont {L.}~\bibnamefont {Li}}, \bibinfo {author} {\bibfnamefont {J.~M.}\ \bibnamefont {Alonso}}, \bibinfo {author} {\bibfnamefont {J.~R.}\ \bibnamefont {Ecker}}, \bibinfo {author} {\bibfnamefont {J.}~\bibnamefont {Kaplan}}, \ and\ \bibinfo {author} {\bibfnamefont {M.~L.}\ \bibnamefont {Guerinot}},\ }\bibfield  {title} {\enquote {\bibinfo {title} {Localization of iron in {Arabidopsis} seed requires the vacuolar membrane transporter {VIT1}},}\ }\href {\doibase 10.1126/science.1132563} {\bibfield  {journal} {\bibinfo  {journal} {Science}\ }\textbf {\bibinfo {volume} {314}},\ \bibinfo {pages} {1295--1298} (\bibinfo {year} {2006})}\BibitemShut {NoStop}%
\bibitem [{\citenamefont {Chu}\ \emph {et~al.}(2017)\citenamefont {Chu}, \citenamefont {Car}, \citenamefont {Socha}, \citenamefont {Hindt}, \citenamefont {Punshon},\ and\ \citenamefont {Guerinot}}]{chu_arabidopsis_2017}%
  \BibitemOpen
  \bibfield  {author} {\bibinfo {author} {\bibfnamefont {H.-H.}\ \bibnamefont {Chu}}, \bibinfo {author} {\bibfnamefont {S.}~\bibnamefont {Car}}, \bibinfo {author} {\bibfnamefont {A.~L.}\ \bibnamefont {Socha}}, \bibinfo {author} {\bibfnamefont {M.~N.}\ \bibnamefont {Hindt}}, \bibinfo {author} {\bibfnamefont {T.}~\bibnamefont {Punshon}}, \ and\ \bibinfo {author} {\bibfnamefont {M.~L.}\ \bibnamefont {Guerinot}},\ }\bibfield  {title} {\enquote {\bibinfo {title} {The {Arabidopsis} {MTP8} transporter determines the localization of manganese and iron in seeds},}\ }\href {\doibase 10.1038/s41598-017-11250-9} {\bibfield  {journal} {\bibinfo  {journal} {Scientific Reports}\ }\textbf {\bibinfo {volume} {7}},\ \bibinfo {pages} {11024} (\bibinfo {year} {2017})}\BibitemShut {NoStop}%
\bibitem [{\citenamefont {Huang}, \citenamefont {Yamaji},\ and\ \citenamefont {Ma}(2024)}]{huang_metal_2024}%
  \BibitemOpen
  \bibfield  {author} {\bibinfo {author} {\bibfnamefont {S.}~\bibnamefont {Huang}}, \bibinfo {author} {\bibfnamefont {N.}~\bibnamefont {Yamaji}}, \ and\ \bibinfo {author} {\bibfnamefont {J.~F.}\ \bibnamefont {Ma}},\ }\bibfield  {title} {\enquote {\bibinfo {title} {Metal transport systems in plants},}\ }\href@noop {} {\bibfield  {journal} {\bibinfo  {journal} {Annual Review of Plant Biology}\ }\textbf {\bibinfo {volume} {75}},\ \bibinfo {pages} {1--25} (\bibinfo {year} {2024})}\BibitemShut {NoStop}%
\bibitem [{\citenamefont {Yang}\ \emph {et~al.}(2022)\citenamefont {Yang}, \citenamefont {Liu}, \citenamefont {Chodankar}, \citenamefont {Antonelli},\ and\ \citenamefont {DiFabio}}]{yang_scanning_2022}%
  \BibitemOpen
  \bibfield  {author} {\bibinfo {author} {\bibfnamefont {L.}~\bibnamefont {Yang}}, \bibinfo {author} {\bibfnamefont {J.}~\bibnamefont {Liu}}, \bibinfo {author} {\bibfnamefont {S.}~\bibnamefont {Chodankar}}, \bibinfo {author} {\bibfnamefont {S.}~\bibnamefont {Antonelli}}, \ and\ \bibinfo {author} {\bibfnamefont {J.}~\bibnamefont {DiFabio}},\ }\bibfield  {title} {\enquote {\bibinfo {title} {Scanning structural mapping at the {Life} {Science} {X}-ray {Scattering} {Beamline}},}\ }\href {\doibase 10.1107/S1600577521013266} {\bibfield  {journal} {\bibinfo  {journal} {Journal of Synchrotron Radiation}\ }\textbf {\bibinfo {volume} {29}},\ \bibinfo {pages} {540--548} (\bibinfo {year} {2022})}\BibitemShut {NoStop}%
\bibitem [{\citenamefont {Yang}(2024)}]{yang_tomo_2024}%
  \BibitemOpen
  \bibfield  {author} {\bibinfo {author} {\bibfnamefont {L.}~\bibnamefont {Yang}},\ }\bibfield  {title} {\enquote {\bibinfo {title} {X-ray scattering based scanning tomography for imaging and structural characterization of cellulose in plants},}\ }\href {\doibase 10.1107/S1600577524004387} {\bibfield  {journal} {\bibinfo  {journal} {Journal of Synchrotron Radiation}\ }\textbf {\bibinfo {volume} {31}},\ \bibinfo {pages} {936--947} (\bibinfo {year} {2024})}\BibitemShut {NoStop}%
\end{thebibliography}%

\end{document}